\documentclass[%
 reprint,
 amsmath,amssymb,
 aps,
prd,
]{revtex4-2}
\usepackage{comment}
\usepackage{graphicx}%
\usepackage{dcolumn}%
\usepackage{bm}%
\usepackage{hyperref}%
\usepackage[mathlines]{lineno}%

\def\Tr{\mathrm{Tr}}

\usepackage{xcolor}
\def\be{\begin{equation}}
\def\ee{\end{equation}}

\usepackage{xcolor}
\usepackage{mathrsfs,bm}

\newcommand{\cR}{\mathcal{R}}

\newcommand{\NS}{\text{NS}}

\newcommand{\X}{\mathfrak{X}}
\newcommand{\Z}{\mathbb{Z}}
\newcommand{\w}{\omega}

\newcommand{\cF}{\mathcal{F}}

\newcommand{\cB}{\mathcal{B}}
\newcommand{\cT}{\mathcal{T}}
\newcommand{\cO}{\mathcal{O}}
\newcommand{\fF}{\mathscr{F}}
\newcommand{\fL}{\mathscr{L}}

\newcommand{\sfT}{\mathsf{T}}
\newcommand{\T}{\mathcal{T}}
\newcommand{\sS}{\mathcal{S}}
\newcommand{\f}{\mathfrak{f}}
\newcommand{\q}{\mathfrak{q}}
\renewcommand{\L}{\mathcal{L}}
\newcommand{\Li}{\mathrm{Li}}
\renewcommand{\Re}{\operatorname{Re}}
\renewcommand{\Im}{\operatorname{Im}}

\usepackage{amsthm}

\theoremstyle{definition}

\theoremstyle{remark}

\usepackage{pdfpages}
\usepackage{pgffor}

\makeatletter
\AtBeginDocument{\let\LS@rot\@undefined}
\makeatother

\begin{document}

\title{Exact Entanglement Negativity in the Dirac CFT}%

\author{Clay Córdova}
 \email{clayc@uchicago.edu}
 \author{Taeyeon Kim}
 \email{taeyeonkim@uchicago.edu}
 \author{Badis Labbedi}
 \email{badis@uchicago.edu}
\affiliation{Leinweber Institute for Theoretical Physics \& Enrico Fermi Institute, University of Chicago, Chicago, Illinois 60637, USA}

\begin{abstract}
We compute exactly the logarithmic negativity of two disjoint intervals in the massless Dirac conformal field theory and the self-dual compact boson at arbitrary cross ratio. Using parity lines and a folding construction, we express ordinary partial-transpose moments as finite products and evaluate their even-replica limit. The negativity decays exponentially with separation, while mutual information decays algebraically. In the crossed channel, chiral fermion parity organizes the positive and negative partial-transpose spectra into rescaled copies of a common spectrum. Both results agree with lattice calculations without fitted parameters.
\end{abstract}
\maketitle

\section{\label{sec:level1}Introduction}

Quantum critical ground states have correlations on all length scales. A basic question is how much of this long-range structure is entanglement shared by separated regions. For a bipartite pure state, entropy measures entanglement between the parts. For disjoint regions, tracing out their complement leaves a mixed state, and the entropy of either region no longer measures their shared entanglement. Mutual information also includes classical correlations. The logarithmic negativity is a computable probe of this mixed-state entanglement \cite{Peres:1996dw,Vidal:2002zz,Plenio:2005cwa},
\begin{equation}
    \mathcal E=\log \Tr |\rho_A^{T_2}|\,,
\end{equation}
where $\rho_A$ is the reduced density matrix on $A=A_1\cup A_2$ and $T_2$ transposes its $A_2$ indices. Nonzero negativity certifies entanglement. It also bounds from above distillable entanglement, which quantifies the rate of Bell pairs extractable by local operations and classical communication \cite{Vidal:2002zz}. Although vacuum entanglement can remain distillable at arbitrarily large separations \cite{Verch:2004vj}, negativity can decay faster than any power while mutual information remains algebraic \cite{Calabrese:2012nk,Parez:2024negativity,Kudler-Flam:2025ucn}. Exponential suppression was observed numerically in massless scalar theories \cite{Marcovitch:2009negativity,Klco:2021geometric}. Partial-transpose moments are also accessible through local randomized measurements \cite{Elben:2020hpu}.

In the vacuum of a $1+1$d conformal field theory (CFT), the negativity of disjoint intervals is a finite function of their cross ratio \cite{Calabrese:2012ew,Calabrese:2012nk}. This function is independent of the ultraviolet cutoff and probes the operator content of the theory beyond its central charge. For $A_i=[u_i,v_i]$, with $u_1<v_1<u_2<v_2$, lengths $\ell_i=v_i-u_i$, and gap $d=u_2-v_1$, the cross ratio is $\X=\ell_1\ell_2/[(\ell_1+d)(\ell_2+d)]\in(0,1)$.
The replica construction expresses $\Tr(\rho_A^{T_2})^n$ as a partition function on a surface of genus $n-1$. For the compact boson these moments are known in terms of Riemann theta functions whose dimension grows with $n$ \cite{Calabrese:2012nk}. The obstacle is the continuation of the even moments, $\sum_a|\lambda_a|^n$, to $n=1$, where $\lambda_a$ are the eigenvalues of $\rho_A^{T_2}$. The odd sequence instead retains their signs and approaches $\Tr\,\rho_A^{T_2}=1$.

Here we determine the negativity for the massless Dirac CFT and the self-dual compact boson, which describes the continuum limit of the antiferromagnetic spin-$\frac12$ Heisenberg chain. Their normalized partial-transpose moments coincide \cite{Coser:2015eba}. For the fermion, we use the ordinary matrix transpose in the Jordan--Wigner occupation basis ordered as $A_1$ followed by $A_2$. This operation turns a Gaussian state into a sum of two Gaussian operators \cite{Eisler:2015tgq}. It differs from the Gaussian partial-time-reversal definition of fermionic negativity \cite{Shapourian:2016cqu} and from the computable cross-norm negativity, whose replica geometry has genus one \cite{Yin:2022toc,Bruno:2023tez}. Earlier work on this quantity includes estimates and bounds \cite{Herzog:2016ohd,Eisert:2018negativity}, numerical extrapolations \cite{DeNobili:2015dla}, and the adjacent-interval negativity spectrum \cite{Ruggiero:2016yjt}. Recent exact calculations concern the chiral current and massless scalar \cite{Arias:2026bqh,Pye:2026siw,Pye:2026ehc}.

Our starting point is to express partial transposition as a chiral rotation of the states exchanged between the intervals. At self-duality, this is a weighted sum of the identity and a $\Z_2$ symmetry line. Such lines probe symmetry on replica surfaces \cite{Casini:2019kex,Shachar:2026mjv,Umasankar:2026xow}. Folding the two intervals onto one arc \cite{CKL1} reduces the problem to Gaussian mixtures (see also \cite{Arxiv261202581}), whose moments are finite products. Continuing the even sequence, we obtain
\begin{equation}\label{eq:E}
    \mathcal E(\X)=\frac{1}{2}\log \frac{\vartheta_3(0,q)}{\vartheta_2(0,q)}\,,\qquad q=\left(\frac{1-\sqrt{\X}}{1+\sqrt{\X}}\right)^2\,.
\end{equation}
Here $\vartheta_j$ are Jacobi theta functions. At large separation, mutual information decays as $I\simeq\ell_1\ell_2/(3d^2)$, whereas $\log\mathcal E\sim-\pi^2d/(4\sqrt{\ell_1\ell_2})$. The interval sizes thus set an exponential decay scale for an upper bound on distillable entanglement, despite the absence of a mass gap. This nonzero negativity is invisible at every finite order in the small-cross-ratio expansion. In the crossed channel, chiral fermion parity determines the signs of the partial-transpose eigenvalues; the positive and negative parts form rescaled copies of a common spectrum. Both the negativity and the spectrum agree with lattice calculations without fitted parameters.

\section{\label{sec:2}Partial transpose as a chiral twist}
\subsection{Transposition as a monodromy}\label{sec:2A}
For $c=1$, $\Tr\, \rho_A^n$ is a four-point function of twist fields $\cT_n,\bar \cT_n$ of dimension $\Delta_n=\frac{1}{12}(n-\frac{1}{n})$ \cite{Calabrese:2004eu,Calabrese:2009ez}. Transposing $A_2$ reverses the gluing of the sheets across it, exchanging $\cT_n$ and $\bar \cT_n$ at $u_2, v_2$ \cite{Calabrese:2012ew}.
For the compact boson with  $\eta=(R/R_\mathrm{sd})^2$, self-dual at $\eta=1$, conformal invariance fixes both moments in terms of the two-interval Rényi function $\cF_n(\eta,x)$  \cite{Calabrese:2009ez,CKL1}:
\begin{align} \label{eq:TrrhonA,TrrhonAT2}
    \begin{aligned}
        \frac{\Tr \,\rho_A^n}{\Tr\, \rho^n_{A_1}\Tr\, \rho^n_{A_2}}&=(1-\X)^{-\frac{1}{6}(n-\frac{1}{n})}\cF_n(\eta,\X)\,,\\
        \frac{\Tr (\rho_A^{T_2})^n}{\Tr\, \rho^n_{A_1}\Tr\, \rho^n_{A_2}}&=(1-\X)^{+\frac{1}{6}(n-\frac{1}{n})}\cF_n(\eta,x_T)\,,
    \end{aligned}
\end{align}
with $x_T=\X/(\X-1)<0$ \cite{Calabrese:2012nk}. The single-interval moments tend to one as $n\to 1$. Until Section~\ref{sec:4}, $n$ is fixed and only the geometry changes, from $x=\X$ to $x=x_T$.

For the self-dual boson, $\cF_n(1,\X)=1$ for $0<\X<1$. Why does continuing this constant to $x_T$ give the wrong answer, $\mathcal E=0$? The point is that a four-point correlator depends on the cross ratio $x$ and its complex conjugate $\bar x$ separately; only on real configurations is $\bar x=x$. Fusing the twist fields at the ends of $A_1$ expands the moment in states $\mathcal O$ of the $n$ copies on a circle around $A_1$,
\begin{align}
\begin{aligned}
    \cF_n(\eta;x,\bar x)=\sum_\cO C_\cO f_\cO(x)\bar f_\cO(\bar x)\,,\\ f_\cO(x)=x^{h_\cO}[1+O(x)]\,,\quad \bar f_\cO(\bar x)=\bar x^{\bar h_\cO}[1&+O(\bar x)]\,,
\end{aligned}
\end{align}
where $h_\cO,\bar h_\cO$ are the chiral weights.

To keep the two arguments conjugate, take $x$ above the origin and $\bar x$ below. Relative to taking both below, the holomorphic block makes one extra turn, $f_\cO\to e^{2\pi ih_\cO}f_\cO$. A single channel shows the effect: $x^h\bar x^h=|x|^{2h}$ is real at $x<0$, while continuing $x^{2h}$ below gives $e^{-2\pi i h}|x|^{2h}$. Consequently, $\cF_n(\eta,x_T)=\mathcal F_n(\eta;x_T+i0,x_T-i0)$ is the continuation along the lower path of the twisted sum
\begin{equation}\label{eq:TwistedSum}
  \widetilde{\mathcal F}_n(\eta,x)=  \sum_\cO C_\cO\, e^{2\pi i h_\cO}f_\cO(x)\bar f_\cO(x)\,.
\end{equation}
This contains no transpose: it is an ordinary replica partition function with $e^{2\pi iL_0}$ inserted on the circle around $A_1$. Since the states there belong to $n$ independent copies, $L_0=\sum_j L_0^{(j)}$ and the insertion factorizes into one rotation per replica. The period matrices on the two banks of the cut differ by the $A_{n-1}$ Cartan matrix (SM, Sec.~\ref{sec:S1}).
\subsection{The self-dual point}
At $\eta=1$, the chiral rotation $e^{2\pi iL_0}$ on each replica takes only two values. A sector with momentum and winding $(m,w)$ has $h_{m,w}=(m+\eta w)^2/(4\eta)$ \cite{CKL1}. At self-duality $h$ is therefore $0$ or $\frac{1}{4}$ modulo integers, according to whether $m+w$ is even or odd. These are the spin-0 and spin-$\frac{1}{2}$ sectors of $\mathfrak{su}(2)_1$.

The topological $\Z_2$ symmetry line $\L$ acts on these sectors by $(-1)^{m+w}$, while the rotation acts by $1$ and $i$ on the even and odd sectors, respectively. Hence, the chiral rotation can be written as a linear combination
\begin{equation}\label{eq:ei2piL0}
    e^{2\pi i L_0}=a_0 \mathbf{1}+a_1 \L\,, \qquad  a_0=\frac{1+i}{2}\,,\ a_1=\frac{1-i}{2}\,.
\end{equation}
On each replica we thus insert either the trivial line or $\L$ around $A_1$.
Expanding the product over replicas gives $2^n$ terms, labeled by words $\sigma\in \{0,1\}^n$, with $\sigma_j=1$ if $\L$ wraps $A_1$ on sheet $j$.

In the Dirac theory, the same weighted sum is obtained using fermion-parity lines \cite{Coser:2015eba,Headrick:2012fk}. Bringing a line onto the cut acts by $\Pi_1=(-1)^{N_{A_1}}$ on both indices of the reduced density matrix $\rho_\fF$. Each sheet therefore carries $\rho_0=\rho_\fF$ or $\rho_1=\Pi_1\rho_\fF\Pi_1$.

When neighboring sheets carry different insertions, the fermion boundary condition around the cycle between them flips. Each $\sigma$ thus selects a spin structure \cite{Coser:2015dvp}. The theta duplication formula shows that summing with weights $a_0,a_1$ reproduces the bosonic phases $1,i$ on each sheet (SM, Sec.~\ref{sec:S2}). The weighted replica traces agree, though the two symmetry lines need not be identified. Summing the ordered products gives, for $0<x<1$,
\begin{equation}\label{eq:tildeFPhi}
\Phi_n(x):=
\widetilde{\mathcal F}_n(1,x)
=\frac{\Tr (a_0\rho_0+a_1\rho_1)^n}{\Tr\,  \rho_\fF^n}\,.
\end{equation}
The operator $a_0\rho_0+a_1\rho_1$ is neither $\rho_A^{T_2}$ nor a density matrix.
We use it only to evaluate $\Phi_n(x)$.
Analytically continuing $\Phi_n(x)$ to $x_T$ then gives
\begin{equation}\label{eq:PhixT}
\frac{\Tr (\rho_A^{T_2})^n}{\Tr\, \rho^n_{A_1}\Tr\, \rho^n_{A_2}}=(1-\X)^{\frac{1}{6}(n-\frac{1}{n})}\Phi_n(x_T)\,.
\end{equation}

\section{\label{sec:3}Folding and the exact moments}
Each word $\sigma$ in $\Phi_n$ specifies which sheets of the replica surface carry a fermion-parity line around $A_1$. We adapt the fold of \cite{CKL1} to express these same traces as correlators on a sphere. The calculation proceeds in four steps (SM, Sec.~\ref{sec:S3A}).

\paragraph*{The fold.}Place the intervals on the unit circle at angles $(-\delta,\delta)$ and $(\pi-\delta,\pi+\delta)$, so that $x=\sin^2\delta$, and set $\mu=2\delta/\pi$. The map $\zeta=z^2=e^{i\theta}$ sends both intervals onto the arc $|\theta|<\pi \mu$. Each point on the arc has two preimages, one in each interval. The fold keeps both: after reflecting the right movers, we combine the values of each of the four chiral Majorana fields at the two preimages into one complex chiral fermion $\chi_a=e^{iH_a}$, $a=1,2,3,4$. The Dirac vacuum becomes the vacuum of the four $\chi_a$ \cite{Rehren:2012wa}.

\paragraph*{The parity line.} Up to normalization, the folded fermion is $\chi_a=e^{i\theta/4}(\psi_{a,1}-i\psi_{a,2})$, where $\psi_{a,j}$ is the Majorana field at the preimage in $A_j$. Since $\Pi_1$ flips only $\psi_{a,1}$, it sends $\chi_a\to -e^{i\theta/2}\chi_a^\dagger$, or $H_a \to -H_a+\theta/2+\pi$. Charge conjugation leaves the vacuum unchanged. The term $\theta/2$ shifts the charge in each channel by half a unit. This is spectral flow by $\mathbf{s}=(\frac{1}{2},\frac{1}{2},\frac{1}{2},\frac{1}{2})$. In radial quantization, the vertex operator $V_\mathbf{s}(0)$ creates the shifted vacuum, and $V_{-\mathbf{s}}(\infty)$ represents its bra.

\paragraph*{Triality.} Sewing along a single arc gives a sphere, since the cover has only two branch points. Each normalized trace is now a correlator of vertex operators with charges $0$ or $\pm \mathbf{s}$ \cite{Alcaraz:2011tn}. It depends on the charges only through their inner products. Since $|\mathbf{s}|^2=1$, we can replace the four half-unit shifts by a unit shift in a single channel. The triality rotation \cite{Tong:2019bbk} realizes this change of variables: it maps $\mathbf{s}$ to $(1,0,0,0)$ and preserves the even charge lattice $D_4$. In three channels, $\Pi_1$ now acts by charge conjugation alone, leaving their vacuum unchanged. In the first, it acts as $\tilde \chi_1\mapsto e^{i\theta} \tilde \chi_1^\dagger$.

\paragraph*{One changed mode.}On the full folded circle, after removing the common Neveu--Schwarz (NS) half-integer phase, the vacuum two-point function $C^\NS=\langle \tilde\chi_1^\dagger \tilde\chi_1\rangle$ in the first channel is the projector $P_+$ onto the modes $e_r=e^{ir\theta}, \ r\ge 0$. The factor $e^{i\theta}$ raises each mode label by one, changing $P_+$ to $P_+-|e_0\rangle\langle e_0|$. The occupied modes now start at $r=1$ rather than $r=0$. Thus the two states $\rho_0$ and $\rho_1$ differ only in the occupation of $e_0$. All other modes factor out of the weighted sum, leaving $e_0$ occupied with weight $a_0$ and empty with weight $a_1$. The sum is therefore Gaussian. Restricting to the arc with $R_\mu$ and writing $1_\mu=R_\mu e_0$, we obtain
\begin{equation}
    C_a=C_\mu^\NS-a_1|1_\mu\rangle\langle 1_\mu|\,,\qquad C_\mu^\NS =R_\mu P_+R_\mu^\dagger\,.
\end{equation}
On the arc, $1_\mu$ is no longer orthogonal to the other restricted modes, but the change in the correlator is still rank one. For a normalized Gaussian operator with correlator $C$, each eigenvalue $c_j$ of $C$ contributes $p_n(c_j)=c_j^n+(1-c_j)^n$ to the $n$th moment. The three unchanged channels cancel in the ratio, leaving
\begin{equation}\label{eq:Phin=det/det}
    \Phi_n=\frac{\det [p_n(C_a)]}{\det [p_n(C_\mu^\NS)]}\,.
\end{equation}

By the determinant lemma, we need only one matrix element of the vacuum resolvent. Using the result of \cite{Klich:2015ina}, we find 
$\det \left[(C_a-z)(C_\mu^\NS-z)^{-1}\right]
    =a_0+a_1[{z}/({z-1})]^\mu$ for
    $z\notin[0,1]$. 
Factor $p_n$ over its roots $z_k$. Its leading coefficient cancels in Eq.~\eqref{eq:Phin=det/det}, and $z_k/(z_k-1)=e^{2\pi i s_k}$, with $s_k=(k+\frac12)/n-\frac{1}{2}$ and $k=0,1,\dots,n-1$. For odd $n$, $s_k=0$ corresponds to no finite root, but we may include it since its factor is $a_0+a_1=1$. Multiplying the determinant ratios and pairing $s_k$ with $-s_k$ gives
\begin{align}
\begin{aligned}\label{eq:Phin=prodk}
    \Phi_n
    =\prod _k (a_0+a_1e^{2\pi i\mu s_k}) =\prod_{s_k>0}\cos (2\pi \mu s_k)\,,
    \end{aligned}
\end{align}
since $(a_0+a_1e^{i\varphi})(a_0+a_1e^{-i\varphi})=\cos \varphi$. 

It remains to continue from $0<x<1$ to $x_T$ at fixed $n$. The product in Eq.~\eqref{eq:Phin=prodk} is entire and even in $\delta$. Since $\sin^2\delta=x_T =-\X/(1-\X)$, we may take $\delta =i\beta$, with $\tanh \beta=\sqrt{\X}$. Each $\cos(2\pi \mu s_k)=\cos(4\delta s_k)$ becomes $\cosh (4\beta s_k)$. Eq.~\eqref{eq:PhixT} then gives, for every integer $n\ge 1$,
\begin{equation}\label{eq:Tr/TrTrcosh}
    \frac{\Tr (\rho_A^{T_2})^n}{\Tr \,\rho^n_{A_1}\Tr\, \rho^n_{A_2}}=(1-\X)^{\frac{1}{6}(n-\frac{1}{n})}\prod_{s_k>0}\cosh (4\beta{s_k})\,.
\end{equation}

For $n=2$, this gives $\Tr (\rho_A^{T_2})^2=\Tr\,\rho_A^2$, as it should. It also reproduces the twist-field fusion exponents as $\X\to 1$, and agrees to machine precision with the theta function evaluated directly on the transposed surface (SM, Sec.~\ref{sec:S3B}).

\begin{figure}[ht!]
    \centering
    \includegraphics[width=0.9\linewidth]{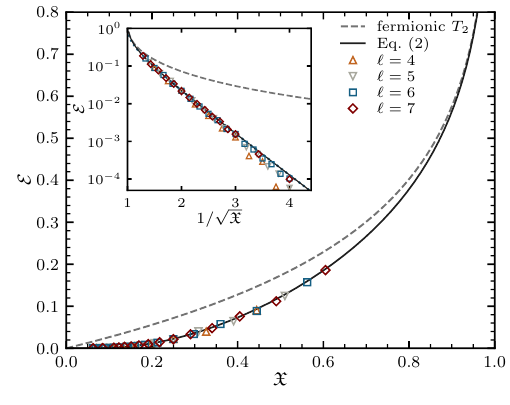}
    \caption{Two-interval logarithmic negativity in the Dirac CFT. Solid: $\mathcal E(\X)$. Dashed: fermionic-transpose negativity, $-\frac{1}{4}\log (1-\X)$. Symbols: ordinary-transpose negativity in the half-filled tight-binding chain, for equal blocks of 4--7 sites at separations $d\ge 2$. Inset: the same data on a log scale against $1/\sqrt{\X}$, showing the decay in Eq. \eqref{eq:Easymp}.}
    \label{fig:E(X)}
\end{figure}
\section{The negativity}\label{sec:4}
\subsection{The replica limit}\label{sec:4A}
For \textbf{even} $n$, the positive modes are $s=(2t-1)/2n$ with $t=1,\dots,n/2$, so the product  in \eqref{eq:Tr/TrTrcosh} has $n/2$ factors $\cosh[2\beta(2t-1)/n]$. To remove $n$ from the upper limit, write $p=e^{-4\beta/n}$ and $\cosh y= \frac{1}{2}e^y(1+e^{-2y})$. Since $p^n=q$, the finite product is a ratio of two infinite products:
\begin{equation}\label{eq:ProdNcosh}
    \prod_{t=1}^{n/2}\cosh \frac{2\beta(2t-1)}{n}=\left(\frac{e^\beta}{2}\right)^{\!n/2}\prod_{t\ge 1}\frac{1+p^{2t-1}}{1+qp^{2t-1}}\,.
\end{equation}
The denominator removes the tail of the infinite tower of fermionic levels: shifting $t$ by $n/2$ multiplies $p^{2t-1}$ by $q$. The expression is holomorphic for $\Re n>0$. At $n={1}$, the prefactor in \eqref{eq:Tr/TrTrcosh} equals one and $p=q$, so the two towers interlock into $\prod_t (1+q^{2t-1})/(1+q^{2t})$. Together with the prefactor $(e^\beta/2)^{1/2}=(2q^{1/4})^{-1/2}$, the Jacobi triple products for $\vartheta_{2}(0,q)$ and $\vartheta_{3}(0,q)$
give Eq. \eqref{eq:E}.

Carlson's theorem fixes the continuation from even integers within the growth class specified in SM, Sec.~\ref{sec:S4}. Reading its value at $n=1$ as the trace norm assumes that the continuum limit commutes with the continuation. In principle, a growing number of tiny eigenvalues could carry trace norm while dropping out of every fixed higher moment. Section~\ref{sec:5} uses the lattice to test this.

\subsection{The spectrum of the partial transpose}\label{sec:4B}
The even moments give the magnitudes but not the signs. To recover the signs, we compare the two sequences. For \textbf{odd} $n$, the positive modes are $s=t/n,\ t=1,\dots,(n-1)/2$, and the same steps give
\begin{equation}\label{eq:ProdOdd}
    \prod_{t=1}^{(n-1)/2}\cosh \frac{4\beta t}{n}=\frac{e^{\frac{\beta}{2}(n-\frac{1}{n})}}{2^{\frac{n-1}{2}}}\prod_{t\ge 1}\frac{1+p^{2t}}{1+qp^{2t-1}}\,.
\end{equation}
Prefactors aside, Eqs.~\eqref{eq:ProdNcosh} and \eqref{eq:ProdOdd} differ only in their numerators, $\prod_{t} ({1+p^{2t-1}})$ and $\prod_{t} ({1+p^{2t}})$: the NS and Ramond partition functions of a chiral Majorana fermion along the replica direction, since $ns_k$ is half-integer for even $n$ and integer for odd $n$. A modular transformation to the crossed channel sends $p^2$ to $\tilde q^{2n}$, with $\tilde q=e^{-\pi^2/4\beta}$, and maps NS to itself and Ramond to NS with the fermion parity inserted \cite{Ginsparg:1988ui}. In this channel $n$ multiplies each mode energy, so both products can be read as moments of a single operator. At every integer $n\ge 1$ (SM, Sec.~\ref{sec:S5}),
\begin{equation}\label{eq:factorization}
    \prod_{s_k>0}\cosh (4\beta s_k)=W(n)\,\Tr\, \Sigma^n\,,\quad \Sigma=(-1)^F\tilde q^K\,,
\end{equation}
where $K=\sum_{m\ge 1}(2m-1)\psi^\dagger_m\psi_m$ is the level operator of a chiral NS fermion, $F$ its fermion number, and
\begin{equation}
W(n)=\frac{e^{\frac{\beta n}{2}+\frac{\pi^2 n}{96\beta}-\frac{\beta}{6n}}}{2^{n/2}\prod_{t\ge 1}(1+qp^{2t-1})}>0
\end{equation}
is the same for even and odd $n$.
The eigenvalues of $\Sigma$ are $(-1)^K\tilde q^K$, since each occupied fermion contributes an odd integer to $K$.

This factorization explains $\mathcal E$ in terms of fermion parity. Since $\Tr\, \rho_{A}^{T_2}=W(1)\,\Tr\,\Sigma=1$ and $\Tr |\rho_{A}^{T_2}|=W(1)\,\Tr|\Sigma|$, the continuation of Sec.~\ref{sec:4A} gives
\begin{equation}\label{eq:Etwisted}
    e^\mathcal E= \Tr |\rho_A^{T_2}|=\frac{\Tr\, \tilde q^K}{\Tr \big[(-1)^F \tilde q^K\big]}=\sqrt{\frac{\vartheta_3(0,\tilde q)}{\vartheta_4(0,\tilde q)}}\,,
\end{equation}
which is the modular transform of Eq.~\eqref{eq:E}. The lowest odd level has relative weight $\tilde q$. This gap accounts for the essential singularity at large separation. 

Let $n_\pm(\lambda)$ count the positive and negative eigenvalues of magnitude larger than $\lambda$, and $d_K$ the number of ways to write $K$ as a sum of distinct odd integers. Let $n_0$ be the counting function obtained by inverting the common factor $\Tr\, \rho^n_{A_1}\Tr\, \rho^n_{A_2}(1-\X)^{\frac{1}{6}(n-\frac{1}{n})}W(n)$ divided by $n$. Interpreting $n_0$ as a counting function assumes a nonnegative density (SM, Sec.~\ref{sec:S5}). A factor $\tilde q^{nK}$ in the moments rescales every magnitude by $\tilde q^K$, so
\begin{align}\label{eq:spectrum}
    \begin{aligned}
        n_\pm (\lambda)&=\sum_{K\, \text{even/odd}} d_K \, n_0(\lambda \tilde q^{-K})\,,\\
        \sum_K d_K\,z^K&=\prod_{m\ge 1}(1+z^{2m-1})\,.
    \end{aligned}
\end{align}
For the tight-binding chain, the constants $c_n$ in $\Tr\, \rho_{A_i}^n=c_n (\ell_i/a)^{-\frac{1}{6}(n-\frac{1}{n})}$ are known exactly \cite{Jin:2003lzd,Calabrese:2010}. Laplace inversion in $\log(1/\lambda)$ then gives $n_0$ without fitted parameters. Setting $c_n=1$ for long intervals gives a Bessel approximation for $n_0$ by saddle-point inversion (SM, Sec.~\ref{sec:S5}).

At fixed $\X$, the lengths and cutoff enter only through $n_0$. 
The first positive copy starts at $K=0$, the first negative one at $K=1$, and the next negative one at $K=3$. Thus, the ratio of the maximal negative eigenvalue magnitude to the maximal positive eigenvalue is
\begin{equation}\label{eq:edge}
    \frac{|\lambda_-|_{
    \max}}{\lambda_{\max}}=\exp\left[-\frac{\pi^2}{4\operatorname{artanh}\sqrt{\X}}\right]\,,
\end{equation}
independently of the cutoff and $c_n$. Deeper in the spectrum the copies overlap and the two signs become equally frequent. As $\X\to 1$, the ratio of the two edge magnitudes tends to one. Neglecting length-independent moment prefactors as in \cite{Ruggiero:2016yjt}, we recover the adjacent-interval counting functions for both signs (SM, Sec.~\ref{sec:S5}).
\begin{figure*}[ht!]
    \centering
    \includegraphics[width=0.9\textwidth]{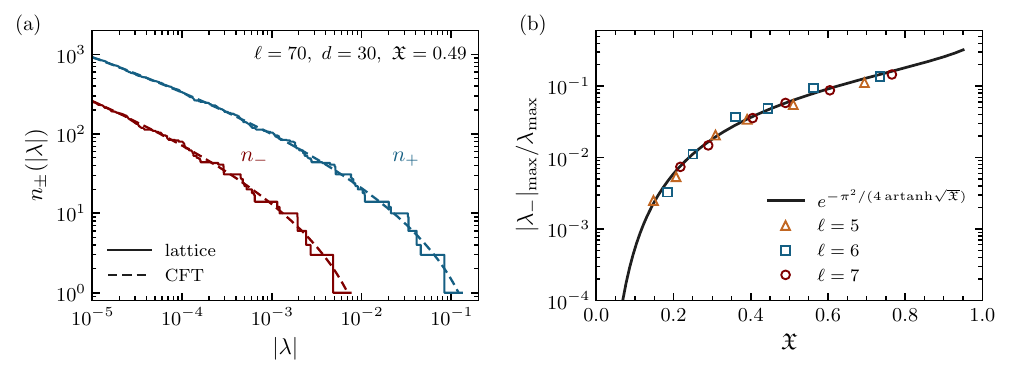}
    \caption{The spectrum of $\rho_A^{T_2}$ in the half-filled tight-binding chain. 
    (a) Counting functions $n_\pm$ for two blocks of $\ell=70$ sites at separation $d=30$ ($\X=0.49$): lattice spectra in a basis truncated to $R=128$ states per block (solid) against Eq. \eqref{eq:spectrum} with the exact constants $c_n$ (dashed).
    (b) Ratio of the two edge magnitudes, Eq.~\eqref{eq:edge} (line), compared with exact diagonalization for blocks of $\ell=5$--$7$ sites at separations $d=1$--$8$.}
    \label{fig:spectrum}
\end{figure*}
\section{Properties and lattice checks}\label{sec:5}
\subsection{Limiting properties}

As $\X\to 1$, $q\simeq  (1-\X)^2/16$, $\vartheta_3(0,q)= 1+O(q)$, and 
$\vartheta_2(0,q)\simeq 2q^{1/4}$ give
\begin{equation}
    \mathcal E=-\frac{1}{4}\log (1-\X)+\frac{1}{2}\log \frac{1+\sqrt{\X}}{2}+O(q)\,,
\end{equation}
whose leading term is the universal adjacent-interval divergence $\frac{c}{4}\log \frac{\ell_1\ell_2}{(\ell_1+\ell_2)d}$ at $c=1$ \cite{Calabrese:2012ew}, since  $1-\X\simeq \frac{(\ell_1+\ell_2)d}{\ell_1\ell_2}$ for $d\ll \ell_i$. 

As $\X\to 0$, the modular transformation $\vartheta_3(0,q)/\vartheta_2(0,q)= \vartheta_3(0,\tilde q)/\vartheta_4(0,\tilde q)$ 
gives
\begin{equation}\label{eq:Easymp}
    \mathcal E\simeq 2\exp \left[-\frac{\pi^2}{4\operatorname{artanh}  \sqrt{\X}}\right]\,,
\end{equation}
so $\log \mathcal E\sim -\pi^2d/(4\sqrt{\ell_1\ell_2})$ for $d\gg \ell_i$. To leading order, the negativity is thus twice the ratio of the edge magnitudes in Eq.~\eqref{eq:edge}. At small $\X$ (OPE limit), the moments are sums over the operators exchanged between the intervals, each contributing a power of $\X$. In the replica limit every such power cancels \cite{Calabrese:2012nk}, and Eq. \eqref{eq:Easymp} shows what remains: an essential singularity at $\X=0$.
The mutual information $I=-\frac{1}{3}\log (1-\X)$ \cite{Casini:2005rm} and the negativity of the fermionic partial transpose, $-\frac{1}{4}\log (1-\X)$ \cite{Shapourian:2016cqu,Herzog:2016ohd}, instead decay as powers.

In the Heisenberg chain, up to logarithmic corrections, the negativity between distant blocks thus decays on the length scale $(4/\pi^2)\sqrt{\ell_1\ell_2}$. Since $\mathcal E$ bounds the distillable entanglement, this makes explicit, for this CFT, the faster-than-polynomial decay found in \cite{Kudler-Flam:2025ucn}. 

\subsection{Lattice checks}
Figure~\ref{fig:E(X)} tests Eq. \eqref{eq:E} without any replica limit. The Heisenberg chain is interacting, so we use the half-filled tight-binding chain, transposed in its occupation basis, which has the same normalized continuum moments \cite{Coser:2015eba}; the XX chain does not \cite{CKL1}. For two blocks of $\ell$ sites at separation $d$, we transpose $\rho_A$ on $A_2$, diagonalize exactly (SM, Sec.~\ref{sec:S6}), and compare with Eq. \eqref{eq:E} at the lattice cross ratio $\X={\ell^2}/{(\ell+d)^2}$. At large separation, where the predicted negativity is exponentially small, the data follow Eq. \eqref{eq:Easymp} over three decades (inset).

For blocks of $\ell=70$ sites, we use a truncated basis (Fig.~\ref{fig:spectrum}(a)). Equation \eqref{eq:spectrum} with the exact $c_n$ reproduces the counting functions of both signs over four decades in $\lambda$. The smaller blocks test the edge ratio \eqref{eq:edge} by exact diagonalization.

\section{Discussion}

The first step, transposition as a chiral rotation, does not use self-duality. In a diagonal rational CFT, $e^{2\pi i L_0}$ depends only on the primary sector and is therefore a combination of Verlinde lines \cite{Verlinde:1988sn,Chang:2018iay},
\begin{equation}\label{eq:SumNu}
    e^{2\pi i L_0}=\sum_\nu c_\nu \L_\nu\,,\quad c_\nu =\sum_{\nu'} S_{0\nu'} e^{2\pi i h_{\nu'}}S_{\nu\nu'}^*\,,
\end{equation}
with $S$ the modular matrix. For $\mathfrak{su}(2)_1$, this is Eq. \eqref{eq:ei2piL0}; for Ising, it is $\L_\sigma/\sqrt{2}+e^{i\pi/8}(1-\L_\varepsilon)/2$. \\

The remaining steps close when the fold maps these lines to unit charges, as at self-duality. At $\eta=2$, the XX chain, the rotation contains chiral half-rotations $e^{\pm i\pi Q_L}$, with $Q_L=(m+2w)/2$. These fold to $|\mathbf{s}|^2=\frac{1}{2}$, as does the Ising line $\L_\varepsilon$, and both lead to the Coulomb gas at half coupling \cite{Grava:2021yjp}. The Kramers--Wannier line $\L_\sigma$ is non-invertible and does not act as a flow at all. These cases and other boson radii remain open. For Ising, only partial results are known \cite{Ares:2021nhe,Rockwood:2022hey}.

In the crossed channel, the even and odd moments differ by a fermion-parity insertion (Sec.~\ref{sec:4B}). Equation~\eqref{eq:SumNu} then suggests that, in general,
the sign structure of the negativity spectrum is governed by the twisted Hilbert spaces of the lines it contains; for Ising, by that of the Kramers--Wannier line.

\begin{acknowledgments}
We thank Jonah Kudler-Flam for insightful discussions on negativity and the spectrum. LLM tools (ChatGPT and Claude) were used to check calculations and numerics, make figures, and literature review. CC and TK are supported by the Simons Collaboration on Global Categorical Symmetries and the US Department of Energy Grant 5-29073. BL acknowledges support from the University of Chicago's Quad grants.
\end{acknowledgments}

\bibliography{apssamp}

\clearpage
\onecolumngrid
\setcounter{equation}{0}\setcounter{figure}{0}\setcounter{table}{0}\setcounter{section}{0}
\renewcommand{\theequation}{S\arabic{equation}}
\renewcommand{\thefigure}{S\arabic{figure}}
\renewcommand{\thetable}{S\arabic{table}}
\renewcommand{\thesection}{S\arabic{section}}
\begin{center}
{\large\bfseries Supplemental Material for: Exact Entanglement Negativity in the Dirac CFT}\\[6pt]
Clay C\'ordova, Taeyeon Kim, and Badis Labbedi\\
{\itshape Leinweber Institute for Theoretical Physics, University of Chicago, Chicago, Illinois 60637, USA}
\end{center}
\vspace{6pt}

We follow the order of the Letter. Section, equation, and figure numbers without an S refer to the Letter. Section~\ref{sec:S1} (Letter, Sec.~\ref{sec:2}\,A) derives the period matrix of the transposed surface. Section~\ref{sec:S2} (Letter, Sec.~\ref{sec:2}\,B) derives the weighted sum of mixed traces from self-dual blocks. Section~\ref{sec:S3} (Letter, Sec.~\ref{sec:3}) proves the four steps of the fold and checks the resulting moments independently. Section~\ref{sec:S4} (Letter, Sec.~\ref{sec:4}\,A) treats the replica limit and its assumptions. Section~\ref{sec:S5} (Letter, Sec.~\ref{sec:4B}) derives the spectrum of the partial transpose, including the counting functions in closed form. Section~\ref{sec:S6} (Letter, Sec.~\ref{sec:5}\,B) describes the lattice computation.

Throughout, $\X\in (0,1)$ is the cross ratio of the four endpoints and $x$ denotes the argument of $\cF_n(\eta,x)$, with $x=\X$ for $\rho_A$ and $x=x_T=\X/(\X-1)$ for $\rho_A^{T_2}$. Sheets of the replica surface are labeled by $l,j=1,\dots,n$, replica Fourier modes by $k=0,\dots,n-1$, with $s_k=(k+\frac{1}{2})/n-\frac{1}{2}$, and canonical cycles of the genus-$(n-1)$ surface by $r,s=1,\dots,n-1$.
 
\section{Period matrix on the transposed surface}\label{sec:S1}
Exchanging the endpoints of the second interval sends $x$ to the negative real axis. How does the period matrix depend on which side of the cut we approach? The two values differ by the $A_{n-1}$ Cartan matrix, but give the same compact boson scaling in Eq.~\eqref{eq:Fnetax}.

The $n$-sheeted replica surface is $y^n=z(z-1)/(z-x)$, of genus $g=n-1$. For $0<x<1$, its period matrix is purely imaginary, $\tau(x)=\Gamma_n(x)$, with \cite{Calabrese:2009ez}
\begin{equation}\label{eq:Gamman}
(\Gamma_n(x))_{r,s} =\frac{2i}{n}\sum_{k=1}^{n-1} \sin \frac{\pi k}{n}\frac{F_{k/n}(1-x)}{F_{k/n}(x)}\cos \frac{2\pi k(r-s)}{n}\,,\qquad F_\alpha(z):={}_2F_1(\alpha,1-\alpha;1;z)\,.
\end{equation}
At $x=x_T<0$, $F_\alpha(x_T)>0$, while $1-x_T>1$ lies on the cut of $F_\alpha$. On the bank $x=x_T+i0$, the connection formula gives $\Im F_\alpha(1-x_T-i0)=-\sin(\pi \alpha)F_\alpha(x_T)$, so each ratio in \eqref{eq:Gamman} acquires the imaginary part $-\sin(\pi\alpha)$, independent of $x_T$. Using $2\sin^2(\pi k/n)=1-\cos (2\pi k/n)$ and discrete Fourier orthogonality gives $(\Re \Gamma_n)_{rs}=\frac{2}{n}\sum_k\sin^2 \frac{\pi k}{n}\cos \frac{2\pi k (r-s)}{n}=\frac{1}{2}C_{rs}$. Hence
\begin{equation}
    \tau_T=\frac{1}{2 }C+iY\,,\qquad Y=\Im \Gamma_n(x_T+i0)\,,\qquad C_{rs}=2\delta_{rs}-\delta_{|r-s|,1}\,.
\end{equation}
These moments at $x_T$ were first written in \cite{Calabrese:2012nk}; here we make explicit the real part of $\tau_T$ and the monodromy relating the two banks. The two banks have the same $Y$, which need not equal $\Im \Gamma_n(\X)$. The lower bank gives $\tau_T-C$. Since $C$ is integral and symmetric, $\tau\to \tau-C$ is a modular transformation: it is the monodromy of the replica surface around $x=0$, a product of Dehn twists around $A_1$ on all sheets. The matrix $Y$ is positive definite by the Riemann bilinear relations, since $\tau_T$ is the period matrix of a smooth curve. 

At arbitrary radius, the compact boson scaling function on the replica surface with period matrix $\tau =R+iY$ is \cite{CKL1, Calabrese:2012nk},
\begin{equation}\label{eq:Fnetax}
    \cF_n(\eta,x)=\frac{\Theta\left(0\bigg|\begin{matrix}
        i\eta Y& R\\ R& iY/\eta
    \end{matrix}\right)}{|\Theta(0|\tau)|^2}\,,\qquad \Theta(0|\Omega)=\sum_{v\in \Z^{d}}e^{i\pi v^\sfT\Omega v}\,,
\end{equation}
where $d$ is the size of $\Omega$. In the numerator, $v=(w,m)$ lists the $g$ winding numbers first and the $g$ momenta second, with Gaussian coefficients proportional to $\eta$ and $1/\eta$, respectively. For $0<x<1$, $R=0$ and this is the familiar $\frac{\Theta(0|i\eta Y)\Theta(0|iY/\eta )}{\Theta(0|i Y)^2}$; on the transposed surface, $R=\frac{1}{2}C$. Both banks give the same value: the shift $\tau\to \tau-C$ multiplies each term of the numerator by $e^{-2\pi im^\sfT Cw}=1$, and $\Theta(0|\tau -C)=\Theta(0|\tau)$ because $m^\sfT Cm$ is even. The denominator equals $\Theta(0|\tau_T)^2$, because $-\bar \tau_T=\tau_T-C$, and it is nonzero, since $\Theta(0|\tau(x))^2=\prod_{k=1}^{n -1}F_{k/n}(x)$ continues to a product whose factors are positive at $x_T<0$.

\section{The self-dual point}\label{sec:S2}

Section~\ref{sec:2}\,B of the Letter replaces the chiral rotation by parity insertions with complex weights and arrives at Eq.~\eqref{eq:tildeFPhi}. We first work at $0<x<1$ and integer $n$; the continuation to $x_T$ is in the geometry, not in $n$. Recall that $a_0=(1+i)/2$ and $a_1=(1-i)/2$. The idea is to write both sides as sums over the same holomorphic blocks. On the boson side, the blocks are labeled by the $\mathfrak{su}(2)_1$ sector running through each cycle, and the chiral rotation multiplies each block by a sign. On the fermion side, each mixed trace is a Dirac partition function with a definite spin structure. The theta duplication formula, a discrete Fourier transform between sectors and spin structures, then shows that the complex weights $a_0,a_1$ produce exactly these signs.\\

\textbf{Boson side:  } At $\eta=1$ the numerator of \eqref{eq:Fnetax} is a lattice sum over $(m,w)\in \Z^{2g}$ with exponent $-\pi (m^\sfT Ym+w^\sfT Y w)+2\pi im^\sfT Rw$. In the variables $m\pm w$ the exponent splits into a holomorphic and an antiholomorphic term, $\frac{i\pi }{2}(m+w)^\sfT\tau(m+w)-\frac{i\pi}{2}(m-w)^\sfT\bar \tau (m-w)$. The two vectors $m\pm w$ are independent except that they have the same parity, one bit $\epsilon_r\in \{0,1\}$ for each cycle $r$. Indeed, any two such vectors give integer $m,w$ by taking half their sum and half their difference. Writing $m\pm w=2p_\pm +\epsilon$, we can sum over $p_+$ and $p_-$ independently at fixed $\epsilon$:
\begin{equation}\label{eq:cFnBeps} 
    \cF_n(1,x)=\sum_\epsilon |B_\epsilon (\tau(x))|^2\,,\qquad B_\epsilon (\tau)=\frac{\Theta \begin{bmatrix}
        \epsilon/2 \\ 0
    \end{bmatrix} (0|2\tau)}{\Theta(0|\tau)}\,.
\end{equation}
In a theta function with characteristic $[{a\atop b}]$, the integer summation variable is shifted to $v+a$ and each term carries the phase $e^{2\pi i (v+a)^\sfT b}$.
The bit $\epsilon_r$ records which $\mathfrak {su}(2)_1$ sector, spin 0 or $\frac{1}{2}$, runs through cycle $\mathcal A_r$. For $0<x<1$, $\tau$ is imaginary, the blocks are real and $\sum_\epsilon B_\epsilon^2=1$, which is the statement that $\cF_n(1,\X)=1$.

On the transposed surface the two factors of $|B_\epsilon|^2$ sit on opposite banks of the cut. Under the monodromy $\tau \to \tau-C$ of Sec.~\ref{sec:S1}, each term $p\in \Z^g$ of $\Theta 
[{\epsilon/2\atop0}]
    (0|2\tau)$ is multiplied by $\exp [-2\pi i (p+\epsilon/2)^\sfT C(p+\epsilon/2)]=(-1)^{\cR(\epsilon)}$, because $p^\sfT Cp$ and $p^\sfT C\epsilon$ are integers, while $\Theta(0|\tau)$ is unchanged. Thus
\begin{equation}\label{eq:B_eps(t-C)}
    B_\epsilon (\tau-C)=(-1)^{\cR(\epsilon)}B_\epsilon(\tau)\,,\qquad \cR (\epsilon)=\frac{1}{2}\epsilon^\sfT C\epsilon\,,
\end{equation}
where $\cR(\epsilon)=\sum_{r=1}^{n-1} \epsilon_r(1-\epsilon_{r-1})$, with $\epsilon_0=\epsilon_n=0$. Each term counts the start of a run, so $\cR$ is the number of runs of ones in the padded string $0\epsilon_1\dots \epsilon_{n-1}0$. Since $\overline{B_\epsilon(\tau _T)}=B_\epsilon(-\bar \tau_T)=B_\epsilon(\tau_T-C)$, Eq. \eqref{eq:cFnBeps}  on the transposed surface becomes $\cF_n(1,x_T)=\sum_\epsilon(-1)^{\cR(\epsilon)}B_\epsilon(\tau_T)^2$.

We can read the same sign from the action of the bosonic line $\L$ on each sheet. The circle $\gamma_j$ around $A_1$ on sheet $j$ is $\gamma_j=\mathcal A_j-\mathcal A_{j-1}$ in the cycle basis of Eq. \eqref{eq:Gamman}, with $\mathcal A_0=\mathcal A_n=0$. The sector is a $\Z_2$ label, so it adds along homology: the state crossing $\gamma_j$ has $(-1)^{m+w}=(-1)^{\epsilon_{j-1}+\epsilon_j}$. By Eq. \eqref{eq:ei2piL0} its phase is $a_0+a_1(-1)^{\epsilon_{j-1}+\epsilon_j}$, which is $1$ when neighboring bits agree and $i$ when they differ. Every run has two ends, so it contributes $i^2=-1$ regardless of its length. The twisted sum \eqref{eq:TwistedSum} at $\eta=1$ is therefore
\begin{equation}\label{eq:Phi_n}
    \widetilde{\mathcal F}_n(1,x)=
    \sum_\epsilon B_\epsilon(\tau(x))^2 \prod_{j=1}^n [a_0+a_1(-1)^{\epsilon_{j-1}+\epsilon_j}]=\sum_\epsilon i^{2\cR(\epsilon)}B_\epsilon(\tau(x))^2=\sum_\epsilon (-1)^{\cR(\epsilon)}B_\epsilon(\tau(x))^2\,,
\end{equation}
and its boundary value at $x_T+i0$, continued from $0<x<1$ with no additional branch choice, is $\cF_n(1,x_T)$. This continuation exists, because each block is holomorphic along a path from $0<x<1$ to $x_T$: the denominator $\Theta(0|\tau(x))^2=\prod_k F_{k/n}(x)$ does not vanish near $x=0$ or on the negative axis. It is also unambiguous, because Eq. \eqref{eq:B_eps(t-C)} gives $B_\epsilon(\tau-C)^2=B_\epsilon(\tau)^2$, so both banks of the cut give the same value. This is why we may continue both factors along the lower path used in the Letter.\\

\textbf{Fermion side: }  In the Dirac theory with fixed spin structure $\fF$, with reduced density matrix $\rho_\fF$ on $A_1\cup A_2$, the line on replica $j$ conjugates the $j$th copy of $\rho_\fF$ by the fermion parity of $A_1$, $\Pi_1=(-1)^{N_{{A_1}}}$. A word $\sigma\in\{0,1\}^n$ recording which replicas carry the line therefore gives the mixed trace
\begin{equation}\label{eq:T(sigma)}
\sfT(\sigma)=\frac{\Tr(\rho_{\sigma_1}\cdots \rho_{\sigma_n})}{\Tr\, \rho_\fF^n}\,,\qquad \rho_0=\rho_\fF\,,\qquad \rho_1=\Pi_1\rho_\fF\Pi _1\,,\qquad \sigma\in \{0,1\}^n\,.
\end{equation}

Since $\Pi_1^2=1$, only the relative parities between neighboring copies survive the cyclic trace, and flipping every $\sigma_j$ changes nothing. Crossing a parity line multiplies a fermion by $-1$. The cycle $\cB_r$ crosses $\gamma_r$ and $\gamma_{r+1}$, so the word flips the fermion boundary condition along $\cB_r$ exactly when $b_r(\sigma)=(\sigma_r+\sigma_{r+1}) \bmod 2$ equals one, giving, for $0<x<1$ \cite{Coser:2015dvp}
\begin{equation}\label{eq:Tsigmatheta}
    \sfT(\sigma)=\frac{\Theta \begin{bmatrix}
        0 \\ b(\sigma)/2
    \end{bmatrix} (0|\tau)^2}{\Theta(0|\tau)^2}\,.
\end{equation}
Section~\ref{sec:S3B} checks this identification word by word through $n=6$ (Table \ref{tab:words}) and the resulting moments directly on the transposed surface (Table \ref{tab:transposed}).\\
    
\textbf{The two sides agree: } The bits $\sigma_j$ label sheets, whereas $\epsilon_r,b_r$ label cycles. To compare the two descriptions, expand both theta factors in Eq.~\eqref{eq:Tsigmatheta}. For summation vectors $m,m'$, the characteristic contributes $(-1)^{(m+m')\cdot b}$.  Sorting the lattice sum in the numerator of \eqref{eq:Tsigmatheta} by the common parity of $m\pm m'$, exactly as on the boson side, gives the theta duplication formula,
\begin{equation}
    \Theta \begin{bmatrix}
        0 \\ b(\sigma)/2
    \end{bmatrix} (0|\tau)^2=\sum_\epsilon(-1)^{\epsilon\cdot b} \ \Theta \begin{bmatrix}
        \epsilon/2 \\ 0
    \end{bmatrix} (0|2\tau)^2\,,\qquad \text{so}\qquad \sfT(\sigma)=\sum_\epsilon(-1)^{\epsilon\cdot b(\sigma)}B_\epsilon^2\,.
\end{equation}
Every mixed trace is a sum of the same blocks, and spin structures $b$ and sectors $\epsilon$ are Fourier dual. With $\epsilon_0=\epsilon_n=0$, $\epsilon\cdot b(\sigma)=\sum_j\sigma_j(\epsilon_{j-1}+\epsilon_j) \bmod 2$, so the weighted sum over words factorizes over replicas,
\begin{equation}
    \sum_{\sigma \in \{0,1\}^n} (-1)^{\epsilon\cdot b(\sigma)}\prod _{j=1}^n a_{\sigma_j}=\prod_{j=1}^n [a_0+a_1(-1)^{\epsilon_{j-1}+\epsilon_j}]\,,
\end{equation}
which is the chiral rotation of the boson side, block by block. Hence, $\sum_\sigma \prod_ja_{\sigma_j}\! \sfT(\sigma)=\Phi_n$. By the multilinearity of the trace, the left side is $\Tr (a_0\rho_0+a_1\rho_1)^n/\Tr\, \rho_\fF^n$, which proves Eq. \eqref{eq:tildeFPhi} of the Letter at every integer $n$ and every $0<x<1$. Its continuation to $x_T$ is that of Eq. \eqref{eq:Phi_n}.

Two distinctions matter here. The Fourier transform between $\epsilon$ and $b$, of the same form as the one relating bosonic and fermionic partition functions \cite{Karch:2019lnn}, is an identity between these replica partition functions, not a fermionization of the theory (at self-duality the $\Z_2$ generated by $(-1)^{m+w}$ is anomalous). Moreover, $a_0\rho_0+a_1\rho_1$ is not a state; only its moments enter.

\section{Folding and the exact moments}\label{sec:S3}
Section~\ref{sec:3} of the Letter evaluates $\Phi_n$ by folding the two intervals onto one arc. Section~\ref{sec:S3A} shows why we need only one Gaussian correlator to compute the weighted sum. Section~\ref{sec:S3B} then checks it independently.
\subsection{The four-step recipe}\label{sec:S3A}

\paragraph{The fold. } Conformal invariance allows us to place the two intervals symmetrically on the unit circle, at angles $(-\delta,\delta)$ and $(\pi-\delta,\pi+\delta)$, with $x=\sin^2\delta$ and $\mu=2\delta/\pi$. The map $\zeta=z^2$ sends $z,-z$ to the same point, so both intervals land on the same arc $\bar A=\{e^{i\theta}: |\theta|<\pi \mu\}$. Each point of $\bar A$ has two preimages, $\pm \sqrt{\zeta}$, one in $A_1$ and one in $A_2$, and going once around $\zeta=0$ exchanges them. The fold keeps both. After the right movers are reflected, the Dirac field on $A_1\cup A_2$ consists of four chiral Majorana fields $\psi_a,\ a=1,\dots,4$, two from each chirality. For each $a$, the values on the two preimages combine into one complex field on the arc \cite{CKL1,Rehren:2012wa},
\begin{equation}\label{eq:chia}
    \chi_a(\theta)=\frac{e^{i\theta/4}}{2}\left[\psi_a(\theta/2)-i\psi_a(\theta/2 +\pi)\right]\,,
\end{equation}
where the factor $\frac{1}{2}$ includes the Jacobian of doubling the angle. In particular, the real and imaginary parts of $e^{-i\theta/4}\chi_a$ recover the two original fields. This map preserves the anticommutators and the vacuum: the Dirac vacuum on $A_1\cup A_2$ becomes the vacuum of the four $\chi_a$ on $\bar A$.

\paragraph{The parity. }  $\Pi_1$ changes the sign of $\psi_a(\theta/2)$, on the $A_1$ preimage, and leaves $\psi_a(\theta/2+\pi)$ unchanged. Substituting into \eqref{eq:chia},
\begin{equation}\label{eq:Pi1onChia}
    \Pi _1 : \quad \chi_a(\theta)\mapsto -e^{i\theta/2}\chi_a^\dagger (\theta)\,,\qquad a=1,2,3,4\,,
\end{equation}
which on the arc is $\chi_a\to -\sqrt{\zeta}\chi_a^\dagger$. Charge conjugation preserves the vacuum, but the phase $e^{i\theta/2}$ shifts the charge. Bosonizing $\chi_a=e^{iH_a}$, this is $H_a\to -H_a+\theta/2+\pi$: a spectral flow by $\mathbf{s}=(\frac{1}{2},\frac{1}{2},\frac{1}{2},\frac{1}{2})$, the same in all four channels. In radial quantization the factor $\zeta^{s_a}$ is the power in the operator product of $\chi_a(\zeta)$ with $V_\mathbf{s}(0)$, where $V_\mathbf{s}=\,:\!e^{i\mathbf{s}\cdot H}\!:$ and $H=(H_1,\dots,H_4)$. Thus $V_\mathbf{s}(0)$ creates the shifted vacuum and $V_{-\mathbf{s}}(\infty)$ represents its bra. The four half-unit shifts have squared length $|\mathbf{s}|^2=4(1/2)^2=1$. The vertex thus has weight $1/2$, the same as a fermion.

\paragraph{Triality. } Now glue the replicas. A mixed trace $\sfT(\sigma)$ glues $n$ copies of the folded plane along $\bar A$. Every copy with $\sigma_j=1$ carries $V_\mathbf{s}$ at its image of $\zeta=0$ and $V_{-\mathbf{s}}$ at its image of $\zeta=\infty$. The cover is a sphere: there are only two branch points, the endpoints of $\bar A$. After division by the vacuum trace, $\sfT(\sigma)$ is a correlator of vertex operators of charge 0 or $\pm \mathbf{s}$ \cite{Alcaraz:2011tn}. Such a correlator, Jacobians included, depends on the charges only through their inner products, which here are $0$ or $\pm |\mathbf{s}|^2=\pm 1$. We may therefore replace $\mathbf{s}$ by another unit vector without changing any $\sfT(\sigma)$. The insertion points stay fixed; only the basis of the four charges changes. For example, take the rotated bosons $\tilde H=OH$ with
\begin{equation}
   O=\frac{1}{2} \begin{pmatrix}
       \, 1&1&1&1\\ 
       \, 1&1&-1&-1\\ 
       \, 1&-1&1&-1\\ 
       \, 1&-1&-1&1
    \end{pmatrix}\,.
\end{equation}
The first row points along $\mathbf{s}$ while the other three are orthogonal to it. Thus $O\mathbf{s}=(1,0,0,0)$. This is a triality rotation \cite{CKL1}: it preserves the even charge lattice $D_4=\{v\in \Z^4:\sum_av_a \in 2\Z\}$, not the individual fermion fields. Indeed $Ov$ has integer entries and even sum $2v_1$ for $v\in D_4$, and $O^2=1$. The constant shift by $\pi$ in every $H_a$ becomes $2\pi$ in the first channel and zero in the others. Hence, for $\tilde \chi_a=e^{i\tilde H_a}$,
\begin{align}
    \begin{aligned}
\Pi_1:\quad \tilde \chi_1 \mapsto e^{i\theta}\tilde \chi_1^\dagger\,,\qquad \tilde \chi_{a>1} \mapsto \tilde \chi_{a>1}^\dagger\,,
    \end{aligned}
\end{align}
so in channels $2,3,4$, the parity acts by charge conjugation alone, and $\rho_0$ and $\rho_1$ coincide there.

\paragraph{One changed mode. } In the first channel, compare the two states through their two-point functions on the full folded circle. After the common Neveu--Schwarz (NS) half-integer phase is removed, the vacuum two-point function $\langle \tilde\chi_1^\dagger \tilde \chi_1\rangle$ is the projector $P_+$ onto the modes $e_r(\theta)=e^{ir\theta}$, with $r\ge 0$: these modes are occupied and those with $r<0$ are empty. Multiplication by $e^{i\theta}$ raises every mode label by one, so $e^{i\theta}P_+e^{-i\theta} = P_+-|e_0\rangle\langle e_0|$ \cite{CKL1}. The two states therefore agree on every mode except the constant one, $e_0=1$, which is occupied in the vacuum and empty after the flow. We take the weighted sum on the full circle first. Since the two states have identical factors on all other modes, this sum is simply
\begin{equation}
(\text{vacuum on the modes $e_{r\neq 0}$ and on the spectators})\otimes (a_0|1\rangle\langle1|+a_1|0\rangle\langle 0|)_{e_0}\,.
\end{equation}

This is a Gaussian operator in which $e_0$ is occupied with weight $a_0$, with two-point function $P_+-a_1|e_0\rangle\langle e_0|$. For $a_0=a_1=\frac{1}{2}$ it is the half-filled mode of \cite{CKL1}. For the complex weights of the Letter it is not a state, but Wick's theorem still holds: at a finite mode cutoff the identity is polynomial in the occupation weight, so it extends from real probabilities to complex weights.

Only now do we restrict to the arc. Since restriction is linear, we obtain the weighted sum of the two restricted operators in the rotated variables. In the measure $d\theta/2\pi$, let $R_\mu$ restrict a function to $\bar A$ and $R^\dagger_\mu$ extend it by zero. Then $1_\mu =R_\mu e_0$ has squared norm $\langle 1_\mu|1_\mu\rangle=\mu$, and the restricted two-point function is
\begin{equation}\label{eq:rank1}
    C_a=R_\mu \left(P_+-a_1|e_0\rangle\langle e_0|\right)R_\mu^\dagger =C_\mu^\NS-a_1|1_\mu\rangle \langle 1_\mu |\,,
    \qquad C_\mu^\NS=R_\mu P_+R_\mu^\dagger\,.
\end{equation}
The changed mode lives on the whole folded circle, not on the arc. Its restriction $1_\mu$ overlaps the other restricted modes, which is why the rank-one change still has to be evaluated rather than read off.

For real occupation probabilities, in the eigenbasis of its two-point function $C$, a Gaussian operator is a product of independent modes, each occupied with weight $c_j$ or empty with weight $1-c_j$. Its $n$th moment is therefore $\prod_j[c_j^n+(1-c_j)^n]=\det [p_n(C)]$, with $p_n(z)=z^n+(1-z)^n$. The determinant identity extends polynomially to complex weights, without assuming that $C_a$ is unitarily diagonalizable. The spectators cancel in the ratio, which gives Eq.~\eqref{eq:Phin=det/det} of the Letter. Both determinants carry the same UV regulator; only their ratio enters. Since $C_a$ and $C_\mu^\NS$ differ by a rank-one term, the ratio needs only one matrix element. Klich, Vaman, and Wong \cite{Klich:2015ina} solved the scalar Riemann--Hilbert problem that determines it. In the form used in \cite{CKL1},
\begin{equation}
    \langle 1_\mu|(C_\mu^\NS-z)^{-1}|1_\mu\rangle=1-\left(\frac{z}{z-1}\right)^\mu\,,\qquad z\notin [0,1]\,,
\end{equation}
with the power equal to one at $z=\infty$. The determinant lemma, $\det (A-a_1|u\rangle\langle u|)=(\det A)(1-a_1\langle u|A^{-1}|u\rangle)$ with $A=C_\mu^\NS-z$, then gives
\begin{align}
\begin{aligned}\label{eq:Rank1det}
    \det \left[(C_a-z)(C_\mu^\NS-z)^{-1}\right]=1-a_1\langle 1_\mu|(C_\mu^\NS-z)^{-1}|1_\mu\rangle=a_0+a_1\left(\frac{z}{z-1}\right)^\mu\,,
    \end{aligned}
\end{align}
which is the determinant ratio used in Sec.~\ref{sec:3} of the Letter. To apply this to Eq. \eqref{eq:Phin=det/det}, factor $p_n(z)$ over its finite roots $z_k$. Its leading coefficient cancels between numerator and denominator, and 
\begin{align}
\begin{aligned}\label{eq:SMPhin=prodk}
    \Phi_n=\prod_k \det \bigg[(C_a-z_k)(C_\mu^\NS-z_k)^{-1}\bigg]
    &=\prod _k \left(a_0+a_1\left(\frac{z_k}{z_k-1}\right)^\mu\right)\,.
    \end{aligned}
\end{align}
The roots solve $z^n=-(1-z)^n$, that is $(\frac{z_k}{z_k-1})^n=(-1)^{n+1}$, so $\frac{z_k}{z_k-1}=e^{2\pi i s_k}$ with $s_k=(k+\frac{1}{2})/n -\frac{1}{2}\in (-\frac{1}{2},\frac{1}{2})$ on the principal branch. For odd $n$, the value $s_k=0$ would require $z=\infty$: $p_n$ then has degree $n-1$, and the missing factor would equal $a_0+a_1=1$. Hence
$
    \Phi_n=\prod _k (a_0+a_1e^{2\pi i\mu s_k})
$, 
which is the first form of Eq.~\eqref{eq:Phin=prodk} of the Letter. Each factor is $a_0+a_1e^{2\pi i\mu s_k}=e^{\pi i\mu s_k}[\cos(\pi \mu s_k)+\sin (\pi \mu s_k)]$, and since $\sum_ks_k=0$, the phases cancel; the pairs $\pm s_k$ give $
    \Phi_n=\prod_{s_k>0}\cos (2\pi \mu s_k)
$, the second form of Eq.~\eqref{eq:Phin=prodk}. 

We recall that when $a_0=a_1=1/2$, each factor is instead $e^{i\pi \mu s_k}\cos (\pi \mu s_k)$, and the same steps give $\prod_{k}\cos (\pi \mu s_k)$, the parity-averaged moments of \cite{CKL1}.

\subsection{Independent checks}\label{sec:S3B}
The calculation above sums over the words before evaluating the moments. We now reverse the order: we compute each word on the folded sphere, then sum. Finally we check the product directly on the original replica surface, without folding.\\

\paragraph{The dictionary, word by word.} For each $\sigma$, we compare a fermion correlator on the sphere with the theta function Eq.~\eqref{eq:Tsigmatheta}.

\begin{figure}[ht!]
    \centering
    \includegraphics[width=0.6\linewidth]{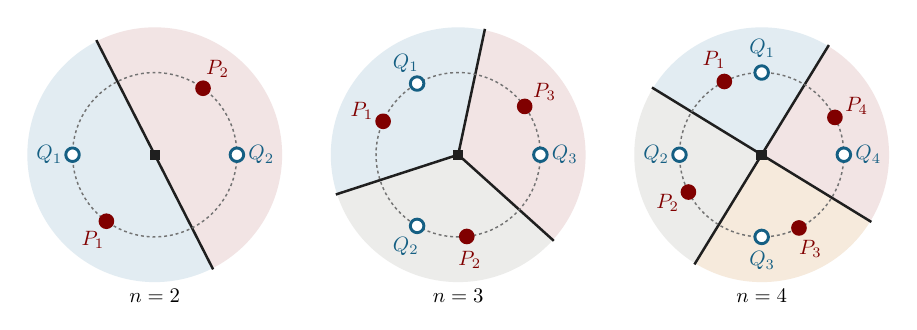}
    \caption{The $n$ folded copies glued along $\bar A$ form a sphere, shown in coordinate $\xi$ for $n=2,3,4$ and $\mu=0.3$. Each wedge is one copy; black rays are copies of $\bar A$. The square at the center is $\xi=0$, the image of one endpoint of $\bar A$. The other endpoint is at $\xi=\infty$. The dotted circle is the real $\zeta$-axis. Copy $j$ contains $P_j$ (filled) and $Q_j$ (open), images of $\zeta=0$ and $\zeta=\infty$.}
    \label{fig:sphere}
\end{figure}

Gluing $n$ folded copies along the single arc gives a sphere, because the cover is branched only at the two endpoints of $\bar A$. The coordinate $\xi=[(\zeta-e^{i\pi \mu})/(\zeta-e^{-i\pi \mu})]^{1/n}$ sends these endpoints to $\xi=0$ and $\xi=\infty$ and maps each copy of the plane to one wedge (Fig.~\ref{fig:sphere}). On copy $j$, $\zeta=0$ and $\zeta=\infty$ map to $P_j=e^{2\pi i(j+\mu)/n}$ and $Q_j=e^{2\pi ij/n}$. A word places $V_\mathbf{s}$ at $P_j$ and $V_{-\mathbf{s}}$ at $Q_j$ for every $j$ in $\sS(\sigma)=\{j:\sigma_j=1\}$. 

Since $|\mathbf{s}|^2=1$, these insertions have the correlators of a single complex fermion, $V_\mathbf{s}\to \psi$ and $V_{-\mathbf{s}}\to \psi^\dagger$ (Sec.~\ref{sec:S3A}). Wick's theorem then gives a Cauchy determinant, which equals the vertex-operator product:
\begin{equation}\label{eq:Cauchy}
    \left\langle\prod_{j\in \sS} \psi(P_j)\psi^\dagger (Q_j)\right\rangle =\det_{j,l\in \sS} \frac{1}{P_j-Q_l}=\frac{\prod_{j<l\in \sS}(P_j-P_l)(Q_l-Q_j)}{\prod_{j,l\in \sS}(P_j-Q_l)}\,.
\end{equation}

At $P_j$ the local coordinate is $\zeta$, and at $Q_j$ it is $u=1/\zeta$. Differentiating the map gives $\xi'(0)=2iP_j\sin (\pi \mu)/n$ in the first coordinate and $(d\xi/du)_{u=0}=-2iQ_j\sin (\pi \mu)/n$ in the second. Each insertion contributes the square root of its Jacobian. Since $P_j-Q_l=2ie^{i\pi (j+l+\mu)/n}\sin [\pi (j-l+\mu)/n]$, these factors cancel the row and column phases of the propagator. Normalizing each bra--ket pair by its one-sheet two-point function fixes the remaining phase. The result is
\begin{equation}\label{eq:minor}
    \sfT(\sigma)=\det_{j,l\in \sS(\sigma)}M_{jl}\,,\qquad M_{jl}=\frac{\sin \pi \mu}{n\sin[\pi(j-l+\mu)/n]}\,.
\end{equation}

The same set $\sS$ labels the rows and the columns, so $\sfT(\sigma)$ is a principal minor of $M$, the propagator of the effective fermion between the sheets. Extending the sine kernel to all integer labels gives $M_{j,l+n}=-M_{jl}$. The fermion therefore returns with a minus sign after traversing all $n$ sheets; a periodic kernel would give the wrong spin structure. Eq. \eqref{eq:minor} is the free-fermion form of the Coulomb-gas representation of \cite{Grava:2021yjp}.
For $n=2$, either word with just one insertion gives $M_{jj}=\cos \delta$, which equals $\vartheta_4(0,e^{i\pi \tau})^2/\vartheta_3(0,e^{i\pi\tau})^2$ at $\tau =\Gamma_2(x)$. In fact $\Phi_2=\sfT(0,1)$: the two equal-insertion terms cancel since $a_0^2+a_1^2=0$, and the two mixed terms have total weight $2a_0a_1=1$. Table \ref{tab:words} compares the two for every word through $n=6$.
\begin{table}[h!]
\caption{Each mixed trace computed two ways: the theta function \eqref{eq:Tsigmatheta} against the Cauchy minor \eqref{eq:minor}.}
\label{tab:words}
\centering
\setlength{\tabcolsep}{10pt}
\begin{tabular}{cccc}
\hline
 & & \multicolumn{2}{c}{$\max_\sigma\big|\sfT_\Theta(\sigma)-\det_{\sS}M\big|$}\\
$n$ & words & $\X=0.3$ & $\X=0.6$\\
\hline
2 & 4  & $2\times10^{-16}$ & $2\times10^{-16}$\\
3 & 8  & $3\times10^{-16}$ & $6\times10^{-16}$\\
4 & 16 & $2\times10^{-16}$ & $2\times10^{-16}$\\
5 & 32 & $4\times10^{-16}$ & $4\times10^{-16}$\\
6 & 64 & $7\times10^{-16}$ & $5\times10^{-16}$\\
\hline
\end{tabular}
\end{table}

Summing the minors with the weights $a_0,a_1$ gives an independent route to $\Phi_n$, without the rank-one lemma. In each column of $a_0I+a_1M$, choose the corresponding column of either $I$ or $M$. Each identity column fixes the corresponding row, leaving a principal minor on the remaining set. By multilinearity, 
\begin{equation}
    \sum_\sigma  a_{\sigma_1} \cdots a_{\sigma_n}\sfT(\sigma)= \det (a_0 I+a_1M)\,.
\end{equation}
To see the diagonalization explicitly, write
\begin{equation}
    M_{jl}=\frac{(-1)^{j-l}}{n} \sum_{k=0}^{n-1}e^{2\pi i (j-l+\mu)s_k}\,.
\end{equation}
Indeed the geometric sum divided by $n$ is $\sin [\pi(j-l+\mu)]/\{n\sin[\pi(j-l+\mu)/n]\}$. Since $(-1)^je^{2\pi ij s_k}=e^{2\pi ij(k+1/2)/n}$, this is the spectral decomposition in the antiperiodic Fourier basis, with eigenvalues $e^{2\pi i \mu s_k}$. Taking the determinant reproduces the first form of Eq. \eqref{eq:Phin=prodk} of the Letter. On the transposed surface, $\mu=2i\beta/\pi$ and $M$ is positive-definite Hermitian with eigenvalues $e^{-4\beta s_k}$.

\paragraph{The moments, directly on the transposed surface.} This check evaluates the compact-boson theta function directly on the transposed surface and compares it with Eq.~\eqref{eq:Tr/TrTrcosh} of the Letter. It uses neither the dictionary nor the fold, only the period matrix of Sec.~\ref{sec:S1}.

Evaluate \eqref{eq:Fnetax} at $\eta=1$ with $\tau_T=\frac{1}{2}C+iY$ computed from Eq. \eqref{eq:Gamman} on the bank $x_T+i0$:
\begin{equation}\label{eq:Fn1xT}
    \cF_n(1,x_T)=\frac{\Theta\left(0\bigg| \begin{matrix}
        i Y& C/2\\ C/2& iY
    \end{matrix}\right)}{|\Theta(0|\tau_T)|^2}\qquad \text{against}\qquad \prod_{s_k>0} \cosh (4\beta s_k)\,,\quad \tanh \beta=\sqrt{\X}\,.
\end{equation}
The numerator is the lattice sum over $(m,w)\in \Z^{2(n-1)}$ with the phase $(-1)^{m^\sfT Cw}$ produced by the half-integral real part. Table \ref{tab:transposed} compares the two sides.

\begin{table}[h!]
\caption{The theta function \eqref{eq:Fn1xT} on the transposed surface against the product $\prod_{s_k>0}\cosh(4\beta s_k)$ of Eq.~\eqref{eq:Tr/TrTrcosh} of the Letter. Entries are the absolute difference.}
\label{tab:transposed}
\centering
\setlength{\tabcolsep}{10pt}
\begin{tabular}{cccc}
\hline
$n$ & $\X=0.2$ & $\X=0.5$ & $\X=0.8$\\
\hline
2 & $4\times10^{-16}$ & $2\times10^{-16}$ & $4\times10^{-16}$\\
3 & $<10^{-16}$       & $1\times10^{-15}$ & $5\times10^{-15}$\\
4 & $2\times10^{-16}$ & $2\times10^{-15}$ & $2\times10^{-15}$\\
\hline
\end{tabular}
\end{table}

\paragraph{The normalization and the fusion exponents.} For $n=2$, the right side of Eq. \eqref{eq:Tr/TrTrcosh} is $(1-\X)^{1/4}\cosh \beta =(1-\X)^{-1/4}$, so $\Tr\, (\rho_A^{T_2})^2=\Tr\, \rho_A^2$, which tests the normalization and the geometric continuation. As $\X\to 1$, the right side scales as $(1-\X)^{\Delta (\T_n^2)-2\Delta _n}$, where $\Delta_n=(n-1/n)/12$ is the scaling dimension of the cyclic twist $\cT_n$, and  $\Delta (\T_n^2)=2\Delta_{n/2}$ for even $n$ and $\Delta_n$ for odd $n$. This is the exponent fixed by fusing the twist fields at $v_1$ and $u_2$ \cite{Calabrese:2012ew}.

\section{The replica limit}\label{sec:S4}

We distinguish two questions: how to continue the even product uniquely in a specified growth class, and when its value at $n=1$ gives the trace norm. For the first, set $n=2N$, so the data are at positive integer $N$ and the desired value is at $N=1/2$. Let $\L(N)$ be the logarithm of the product in Eq.~\eqref{eq:ProdNcosh} with $q=e^{-4\beta}$:
\begin{equation}\label{eq:L(N)}
    \L(N)=N(\beta -\log 2)+\sum_{t\ge 1} \left[h_1\left((2t-1)\frac{2\beta}{N}\right)-h_q \left((2t-1)\frac{2\beta}{N}\right)\right]\,,\qquad h_\kappa(E)=\log (1+\kappa e^{-E})\,.
\end{equation}
The sum converges locally uniformly for $\Re N>0$ and defines a holomorphic interpolation of the logarithm of the even product. To bound its growth, use the Mellin representation, valid for $\kappa \in \{1,q\}$ and $z_0>1$,
\begin{equation}\label{eq:Mellin}
    \sum_{t\ge 1} h_\kappa \left((2t-1)\frac{2\beta}{N}\right)=\int_{z_0-i\infty}^{z_0+i\infty} \frac{dz}{2\pi i}\,\Gamma(z)\left[ - \Li_{z+1}(-\kappa) \right](1-2^{-z}) \,\zeta_R(z) \left(\frac{2\beta}{N}\right)^{-z}\,,
\end{equation}
where $\operatorname{Li}$ is the polylogarithm and $\zeta_R$ is the Riemann zeta function. Expanding the logarithm gives the polylogarithm after the Mellin transformation; summing over odd levels gives $(1-2^{-z})\zeta_R(z)$. Moving the contour to $\Re z=-\frac{1}{2}$ crosses only the pole of $\zeta_R$ at $z=1$; the apparent pole of $\Gamma $ at $z=0$ is canceled by $(1-2^{-z})$. Hence,
\begin{equation}
    \L(N)=\gamma_1N+\varrho(N)\,,\qquad \gamma_1=\beta-\log 2+\frac{\pi^2/12+\Li_2(-q)}{4\beta}\,,\qquad |\varrho(N)|\le K_\beta |N|^{4/5}\quad (\Re N\ge 1)\,,
\end{equation}
and any exponent larger than $\frac{3}{4}$ can be used in place of $\frac{4}{5}$: on the new contour, $z=-1/2+iy$, so $z+1$ lies on the critical line and $\Li_{z+1}(-1)=-(1-2^{-z})\zeta_R(z+1)$ is controlled by the convexity bound $|\zeta_R(\frac{1}{2}+iy)|\lesssim (1+|y|)^{1/4+\epsilon}$. Indeed, Stirling's formula and the zeta functional equation give $|\Gamma(z)\zeta_R(z)| \lesssim e^{-\pi |\Im z|/2}$ there, while $\operatorname{Li}_{z+1}(-q)$ is bounded. With $D=\pi/2-|\arg N|\ge 1/|N|$ for $\Re N\ge 1$, integration gives $|\varrho (N)|\lesssim_{\beta,\epsilon}|N|^{-1/2}D^{-5/4-\epsilon}\le |N|^{3/4+\epsilon}$.

The continued normalized moments, including the factor $(1-\X)^{\frac{1}{6}(n-\frac{1}{n})}$ of Eq.~\eqref{eq:Tr/TrTrcosh} of the Letter, are therefore of exponential type in this half-plane, with type less than $\pi$ along vertical lines. Carlson's theorem, applied after shifting $N$ by one, fixes the interpolation among functions holomorphic on a common connected domain reaching $N=1/2$ and satisfying these bounds.

At $N=1/2$, the factor $(1-\X)^{\frac{1}{6}(n-\frac{1}{n})}$ equals one and $2\beta/N=4\beta$, so that
\begin{equation}
    \L\left(\frac{1}{2}\right)= \frac{\beta-\log 2}{2}+\sum _{t\ge 1} \left[\log (1+q^{2t-1})-\log (1+q^{2t})\right]\,.
\end{equation}
The Jacobi triple products, with $q^{1/4}=e^{-\beta}$, give $\L(\frac{1}{2})=\frac{1}{2}\log [\vartheta_3(0,q)/\vartheta_2(0,q)]$. The modular transformation gives the large-separation form.  

At a finite lattice cutoff the even-moment continuation exists without any assumption: if $\lambda_a$ are the eigenvalues of $\rho_A^{T_2}$, then $F_\mathrm{lat}(N)=\sum_a|\lambda_a|^{2N}$ is holomorphic for $\Re N>0$, bounded on vertical lines, and equal to $\Tr |\rho_A^{T_2}|$ at $N=1/2$. For comparison with the CFT we divide $F_\mathrm{lat}(N)$ by $\Tr \,\rho_{A_1}^{2N}\,\Tr\, \rho_{A_2}^{2N}$, which is one at $N=1/2$. Convergence of this ratio at each positive integer does not itself imply convergence at $N=1/2$. If the normalized lattice moments have a continuum limit through $N=1/2$ that is holomorphic and satisfies the growth bounds above, uniqueness identifies its value there with $e^{\L(1/2)}$. The direct lattice calculation in the Letter tests this prediction for the trace norm.

\section{The spectrum of the partial transpose }\label{sec:S5}
We now combine the even and odd moments to obtain Eqs.~\eqref{eq:ProdOdd}--\eqref{eq:edge} of the Letter. We write $(x;y)_\infty=\prod_{t\ge 0} (1-xy^t)$.

\paragraph{Odd continuation. } For odd $n$, the positive modes are $s=t/n,\ t=1,\dots,(n-1)/2$. With $\cosh y=\frac{1}{2}e^y(1+e^{-2y})$ and $\sum_{t=1}^{(n-1)/2} t=(n^2-1)/8$,
\begin{equation}
    \prod_{t=1}^{(n-1)/2}\cosh \frac{4\beta t}{n}=2^{-\frac{n-1}{2}}e^{\frac{\beta}{2}(n-\frac{1}{n})}\prod_{t=1}^{(n-1)/2} (1+p^{2t})\,,\qquad p=e^{-4\beta/n}\,.
\end{equation}
Since $p^n=q$, the factors with $t=\frac{n-1}{2}+t'$ are $1+p^{n-1+2t'}=1+qp^{2t'-1}$, so the finite product is $(-p^2;p^2)_\infty/(-qp;p^2)_\infty$, which is Eq.~\eqref{eq:ProdOdd} of the Letter. Its logarithm has the Mellin representation \eqref{eq:Mellin} for the denominator, and the same representation with $(1-2^{-z})\zeta_R(z)(4\beta/n)^{-z}$ replaced by $\zeta_R(z)(8\beta/n)^{-z}$ for the numerator. The additional pole of $\Gamma$ at $z=0$ contributes an $n$-independent constant, so the bounds of Sec.~\ref{sec:S4} hold unchanged, and Carlson's theorem applied with $n=2N+1$ fixes the odd continuation in the same class as the even one.

\paragraph{Spin structures and the modular transformation.} The numerator of each infinite-product ratio is, up to normalization, a chiral Majorana partition function on the circle formed by the $n$ replicas: since $ns_k=k+\frac{1}{2}-\frac{n}{2}$, the replica fermion is in the NS sector for even $n$ and in the Ramond one for odd $n$. 
Set $\q=p^2=e^{2\pi i\tau},\ \tau=4i\beta/(\pi n)$, where $\tau$ is now the modular parameter of the chiral fermion, not the period matrix of Sec.~\ref{sec:S1}. Recall Weber's functions \cite{weber1908lehrbuch3}
\begin{equation}
    \f(\tau)=\q^{-\frac{1}{48}}\prod_{m\ge 1}(1+\q^{m-\frac{1}{2}})\,, \qquad \f_1(\tau)=\q^{-\frac{1}{48}}\prod_{m\ge 1}(1-\q^{m-\frac{1}{2}})\,,\qquad \f_2(\tau)=\sqrt{2}\,\q^{\frac{1}{24}}\prod_{m\ge 1}(1+\q^{m})\,.
\end{equation}
Up to the vacuum energy, these are the partition functions of a chiral fermion in the NS sector, in the NS sector with $(-1)^F$ inserted, and in the Ramond sector \cite{Ginsparg:1988ui}. The numerators of Eqs.~\eqref{eq:ProdNcosh} and \eqref{eq:ProdOdd} are $(-p;p^2)_\infty=\q^{1/48}\f(\tau)$ and $(-p^2;p^2)_\infty=\q^{-1/24}\f_2(\tau)/\sqrt{2}$, with $\q^{1/48}=e^{-\beta/(6n)}$ and $\q^{-1/24}=e^{\beta/(3n)}$. The even and odd sequences then take the common form 
\begin{equation}\label{eq:sequences}
    \prod_{s_k>0} \cosh (4\beta s_k)= \frac{e^{\beta n/2 -\beta/(6n)}}{2^{n/2}(-qp;p^2)_\infty} \times \begin{cases}
        \f(\tau)\qquad &n\text{ even}\,,\\
        \f_2(\tau)\qquad &n\text{ odd}\,.
    \end{cases}
\end{equation}
Under $\tau \to \tilde \tau=-1/\tau =i\pi n/(4\beta)$, Weber's functions obey $\f(\tau)=\f(\tilde \tau)$ and $\f_2(\tau)=\f_1(\tilde \tau)$: the modular transformation preserves the NS sector and maps the Ramond sector to the NS one with $(-1)^F$ inserted. The point of this transformation is that $n$, rather than $1/n$, now multiplies the energy of each mode. Setting $\tilde q=e^{-\pi ^2/(4\beta)}$, the dual nome is $e^{2\pi i \tilde \tau}=\tilde q^{2n}$, so $\f(\tilde \tau)=\tilde q^{-n/24}(-\tilde q^n;\tilde q^{2n})_\infty$ and $\f_1(\tilde \tau)=\tilde q^{-n/24}(\tilde q^n;\tilde q^{2n})_\infty$, with $\tilde q^{-n/24}=e^{\pi^2 n/(96\beta)}$. After extracting $\tilde q^{-n/24}$, the two products are $\Tr\, \Sigma^n$ for even and odd $n$ because $\Sigma ^n=(-1)^{nF}\tilde q^{nK}$ and each level contributes $1\pm \tilde q^{n(2m-1)}$. Inserting into \eqref{eq:sequences} gives Eq.~\eqref{eq:factorization} of the Letter at every integer $n\ge 1$, with
\begin{equation}
    W(n)=\frac{e^{\beta n/2+\pi^2n/(96\beta)-\beta/(6n)}}{2^{n/2}(-qp;p^2)_\infty}\,.
\end{equation}
At $n=1$, $W(1)\Tr\, \Sigma =1$, which is $\Tr\, \rho_A^{T_2}=1$. The identities hold for the products continued in $n$: for the right sides $P_e,P_o$ of Eqs. \eqref{eq:ProdNcosh} and \eqref{eq:ProdOdd}, we checked $P_e=W(n)(-\tilde q^n;\tilde q^{2n})_\infty$ and $P_o=W(n)(\tilde q^n;\tilde q^{2n})_\infty$ to 17 digits at $n=0.5,1,1.5,2,3,4.7$ and $\X=0.37$.

\paragraph{The sign rule.} Expanding $\Tr\, \Sigma^n=\prod_{m\ge 1}[1+(-1)^n\tilde q^{n(2m-1)}]$, a level with $k$ occupied modes of energies $2m_1-1,\dots,2m_k-1$ has $K=\sum_i(2m_i-1)$ and fermion parity $(-1)^k=(-1)^K$. Hence, $\Tr\, \Sigma ^n=\sum_K d_K[(-1)^K\tilde  q^K]^n$, with $d_K$ the number of partitions of $K$ into distinct odd parts: the eigenvalues of $\Sigma$ are $(-1)^K\tilde q^K$ with multiplicity $d_K$, positive for even $K$ and negative for odd $K$.

\paragraph{The negativity and the sign share.} Assuming the spectral interpretation of the continued sequences as in Sec.~\ref{sec:S4}, write $R_e(n)=\sum_a|\lambda_a|^n$ and $R_o(n)=\sum_a\operatorname{sgn}(\lambda_a)|\lambda_a|^n$, so that $R_\pm =\frac{1}{2}(R_e\pm R_o)$ are the moments of the positive eigenvalues and of the magnitudes of the negative eigenvalues. By Eq.~\eqref{eq:factorization},
\begin{equation}
    \frac{R_o(n)}{R_e(n)}=\frac{\f_1(\tilde \tau)}{\f(\tilde \tau)}=\prod _{m\ge 1} \frac{1-\tilde q^{n(2m-1)}}{1+\tilde q^{n(2m-1)}}=\sqrt{\frac{\vartheta_4(0,\tilde q^n)}{\vartheta_3(0,\tilde q^n)}}\,.
\end{equation}

\begin{figure}
    \centering
    \includegraphics[width=0.5\linewidth]{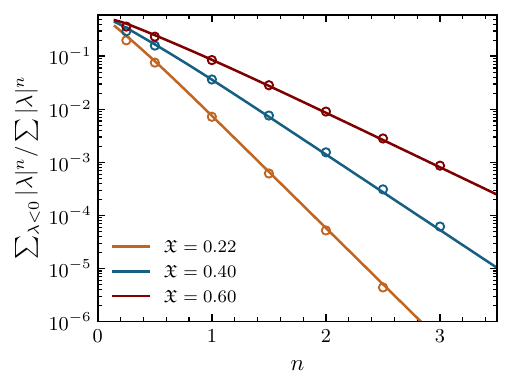}
    \caption{Share of the $n$th absolute moment carried by negative eigenvalues, Eq.~\eqref{eq:negshare} (lines), against the tight-binding spectra for $\ell=7$ (circles) at three cross ratios. No fitted parameters.}
    \label{fig:shares}
\end{figure}

At $n=1$, $R_o=1$, so $e^\mathcal E=R_e(1)$ is Eq.~\eqref{eq:Etwisted} of the Letter. The share of the $n$th absolute moment carried by negative eigenvalues follows:
\begin{equation}\label{eq:negshare}
    \frac{\sum_{\lambda_a<0} |\lambda_a|^n}{\sum_a |\lambda_a|^n}=\frac{1}{2}\left[1-\sqrt{\frac{\vartheta_4(0,\tilde q^n)}{\vartheta_3(0,\tilde q^n)}} \right]\,,
\end{equation}
independent of the cutoff and of the constants $c_n$ (Fig.~\ref{fig:shares}). Equivalently, the two moment sequences are related by a fixed function of $Q=\tilde q^n$,
\begin{equation}
    R_-(n)=T(\tilde q^n)R_+(n)\,,\qquad T(Q)=\frac{\sqrt{\vartheta_3(0,Q)}-\sqrt{\vartheta_4(0,Q)}}{\sqrt{\vartheta_3(0,Q)}+\sqrt{\vartheta_4(0,Q)}}=Q+Q^3-Q^7-Q^9-Q^{11}+2Q^{15}+\cdots\,.
\end{equation}

Since $R_\pm(n)^{1/n}$ tend to the largest positive and the largest negative magnitude as $n\to \infty$, and $T(Q)\simeq Q$, the negative-to-positive edge ratio is $\lim_{n\to\infty} T(\tilde q^n)^{1/n}=\tilde q$, which is Eq.~\eqref{eq:edge}.

\paragraph{The counting functions.} Let $n_\pm(\lambda)$ count eigenvalues of the indicated sign with magnitude above $\lambda>0$. Each eigenvalue contributes $n\int_0^{|\lambda_a|}\lambda^{n-1}d\lambda=|\lambda_a|^n$. Summing gives a Laplace transform in $E=\log(1/\lambda)$,
\begin{equation}
    R_\pm(n) =n\int_0^\infty d\lambda\ \lambda^{n-1} n_\pm (\lambda)=n\int_{-\infty}^\infty dE\ e^{-nE} n_\pm(e^{-E})\,.
\end{equation}
By the sign rule, $R_\pm (n)=M_0(n)\sum_{K \text{ even/odd}}  d_K\tilde q^{nK}$, where $M_0(n)=\Tr\, \rho^n_{A_1}\Tr\, \rho_{A_2}^n(1-\X)^{\frac{1}{6}(n-\frac{1}{n})}W(n)$ is common to both signs. Each factor $\tilde q^{nK}$ shifts $E$ by $K\pi^2/(4\beta)$, or equivalently multiplies the magnitudes by $\tilde q^K$. A rescaled magnitude exceeds $\lambda$ if and only if the original one exceeds $\lambda\tilde q^{-K}$. Thus
\begin{equation}
    n_\pm (\lambda)=\sum_{K \text{ even/odd}} d_Kn_0(\lambda \tilde q^{-K})\,,\qquad      n_0 (e^{-E})=\fL^{-1} \left[\frac{M_0(n)}{n}\right](E)\,,
\end{equation}
which is Eq. \eqref{eq:spectrum} of the Letter. This inversion is linear. Interpreting $n_0$ as a counting function requires the additional assumption that its density is nonnegative. The lattice comparison of Fig.~\ref{fig:spectrum} tests the resulting $n_\pm$, not the positivity of $n_0$ separately.

\paragraph{Exact inversion.} In the scaling limit, write $\Tr\, \rho_{A_i}^n=c_n(\ell_i/a)^{-\frac{1}{6}(n-\frac{1}{n})}$ and $b_0=\frac{1}{6}\log [\ell_1\ell_2/(a^2(1-\X))]$, so that $M_0(n)=c_n^2e^{-b_0(n-\frac{1}{n})}W(n)$. Both factors are exponentials of Laplace transforms $\fL[f](n)=\int_0^\infty du\, e^{-nu}f(u)$, up to a linear term:
\begin{equation}
    \log[e^{-b_0(n-\frac{1}{n})}W(n)]=-\alpha n+\fL[h](n)\,,\quad \log c_n=-\alpha_c n+ \fL[h_c](n)\,.
\end{equation}
For the conformal factor,
\begin{equation}
    \alpha=b_0+\frac{1}{2}\log 2-\frac{\beta}{2}-\frac{\pi^2}{96\beta}-\frac{\Li_2(-q)}{8\beta}\,,\qquad h(u)=b_0-\frac{\beta}{6}-\frac{4\beta}{\pi^2}\sum_{k\ge 1}\frac{(-1)^k}{k^2}\frac{q\cos \frac{4\beta u}{\pi k}+q^2}{1+2q\cos \frac{4\beta u}{\pi k} +q^2}\,.
\end{equation}
For the half-filled tight-binding chain, the Fisher--Hartwig constants are \cite{Jin:2003lzd,Calabrese:2010}
\begin{align}
\log c_n&=-\frac{\log 2}{6}\bigg(n-\frac1n\bigg)+4n\int_0^\infty dt\,
[\tanh(\pi nt)-\tanh(\pi t)]
\Im\log\Gamma\bigg(\frac12+it\bigg)\,,
\end{align}
for which $\alpha_c=\frac{\log2}{6}-4\int_0^\infty dt[1-\tanh (\pi t)]\Im\log \Gamma (\frac{1}{2}+it)\simeq 0.39522$ and $h_c(u)=\frac{\log 2}{6}-\frac{2}{\pi^2}\sum_{k\ge 1} \frac{(-1)^{k-1}}{k^2}\Re \psi (\frac{1}{2}+\frac{iu}{2\pi k})$. Since $\fL[\theta_H](n)=1/n$, with $\theta_H$ the unit step, and a product of transforms is the transform of a convolution,
\begin{equation}
    n_0(e^{-E})=\sum_{r\ge 0} \frac{1}{r!}\left[\theta_H * (h+2h_c)^{*r}\right](E-\alpha-2\alpha_c)\,,
\end{equation}
a convergent series. In particular, the largest eigenvalue is $\lambda_{\max}=e^{-\alpha-2\alpha_c}$, and the largest negative one is $-\tilde q \lambda_{\max}$.

Without the $c_n$, as in \cite{Ruggiero:2016yjt}, and for $b=b_0-\beta/6\gg1$, the saddle point of the inversion at $n_*=\sqrt{b/L}$, with $L=\log(\lambda_M/\lambda)$, gives
$
    n_0\simeq g(b/\xi)I_0(2\xi),
$ with $\xi=\sqrt{bL},\ \lambda_M=e^{-b+\beta/3+\pi^2/(96 \beta)}/\sqrt{2}$ and $g(n)=\prod_{t\ge 1}(1+qe^{-4\beta (2t-1)/n})^{-1}$: the Bessel form of \cite{Ruggiero:2016yjt}, dressed by $g(n_*)$.

\paragraph{The adjacent limit.} As $\X\to 1, \ \beta\to \infty$ and, at fixed $n$, $p=e^{-4\beta/n}\to 0$, so the infinite products in Eqs. \eqref{eq:ProdNcosh} and \eqref{eq:ProdOdd} tend to one. Still setting $c_n=1$, the even and odd moments become
\begin{equation}
    R_e(n)\simeq \Lambda_1^ne^{b_0/n}\,,\qquad R_o(n)\simeq \sqrt{2} \Lambda_1^n e^{(b_0-\beta/2)/n}\,,\qquad \Lambda_1=\frac{e^{-b_0+\beta/2}}{\sqrt{2}}\,,
\end{equation}
with the same scale for both. To compare with strictly adjacent intervals, we separate the dependence on $\ell_1,\ell_2$ from that on the gap $d$. In the regime $a\ll d\ll \ell$, write $r=d/a$ and define
\begin{equation}
    \tilde b_\mathrm{adj}=\frac{1}{6}\log \frac{(\ell_1\ell_2)^2}{a^3(\ell_1+\ell_2)}\,,\qquad  b_\mathrm{adj}=\frac{1}{12}\log\frac{ \ell_1\ell_2(\ell_1+\ell_2)}{a^3}\,.
\end{equation}
These are the even and odd parameters $\tilde b,b$ of \cite{Ruggiero:2016yjt}, Eqs. (31) and (34), at $c=1$. Indeed, $1-\X\simeq (\ell_1+\ell_2)d/\ell_1\ell_2$ and $e^\beta \simeq 2/\sqrt{1-\X}$ give $b_0\simeq \tilde b_\mathrm{adj}-\frac{1}{6}\log r$ and $b_0-\beta/2\simeq b_\mathrm{adj}+\frac{1}{12}\log r-\frac{1}{2}\log 2$. Substitution gives
\begin{equation}
    R_e(n)\simeq r^{-(n+2/n)/12}e^{-nb_\mathrm{adj}+\tilde b_\mathrm{adj}/n}\,,\qquad R_o(n)\simeq 2^{(1-1/n)/2}r^{-(n-1/n)/12}e^{-b_\mathrm{adj}(n-1/n)}\,.
\end{equation}
In particular, the $\sqrt{2}$ in the odd moment combines with $2^{-1/(2n)}$ to give a prefactor equal to one at $n=1$.

\cite{Ruggiero:2016yjt} neglects parity-dependent, length-independent prefactors passing from Eq. (29) to (30). At fixed $r$, dropping the prefactors above gives precisely their two moment sequences. To invert $R_\pm/n =\frac{1}{2n}(R_e\pm R_o)$ in this fixed-$n$ approximation, set $L=\log (e^{-b_\mathrm{adj}}/\lambda)>0$. The inverse Laplace transform of $e^{B/n}/n$ at $L$ is $\sum_{k\ge 0}(BL)^k/(k!)^2=I_0(2\sqrt{BL})$. Thus
\begin{equation}
    n_\pm(\lambda)\simeq \frac{1}{2}\left[I_0(2\sqrt{\tilde b_\mathrm{adj}L}) \pm I_0(2\sqrt{ b_\mathrm{adj}L}) \right]\,,
\end{equation}
which is Eq. (35) of \cite{Ruggiero:2016yjt}, including the full dependence on $\ell_2/\ell_1$. This comparison does not determine the moment prefactors at strict adjacency. Since the fixed-$n$ limit is not uniform at large $n$, we use \eqref{eq:edge} for the edges: their magnitude ratio tends to one as $\X\to 1$.

\paragraph{The levels of $\Sigma$.}  They have a direct origin in the rank-one determinant of Sec.~\ref{sec:3} of the Letter: on the transposed geometry, its zeros are formal one-particle levels with occupation outside $[0,1]$, and occupying one flips the sign of a many-body weight. Write $\w=z/(z-1)$. Since $a_0/a_1=i$, the rank-one determinant \eqref{eq:Rank1det} vanishes when $\w^\mu=-i$, that is $\mu \log \w=-i\pi /2+2\pi ik$. On the transposed geometry $\mu=2i\beta/\pi$, so $\log \w$ is real and   
\begin{equation}
    \w_k=\tilde q^{1-4k}\,,\qquad k\in \Z\,.
\end{equation}
The exponents $1,-3,5,-7,9,\dots$ run once over all odd integers in magnitude. The corresponding $z_k=\w_k/(\w_k-1)$ lie outside $[0,1]$, with $z_k/(1-z_k)=-\w_k$. As a one-particle occupation, such a level contributes $z_k^n+(1-z_k)^n$ to the $n$th moment, which equals $(1-z_k)^n[1+(-\tilde q^{|1-4k|})^n]$ for $\w_k<1$ and  $z_k^n[1+(-\tilde q^{|1-4k|})^n]$ for $\w_k>1$. Up to these $n$th powers, the product over all zeros is $\prod _{m\ge 1}[1+(-1)^n\tilde q^{n(2m-1)}]=\Tr\, \Sigma^n$. The zeros of the determinant are therefore the levels of $\Sigma$, and occupying one of them costs $\tilde q^{2m-1}$ and flips the sign. On the transposed geometry $\mu$ is imaginary, so $C_a$ is a formal continuation rather than a correlator on a real arc; the identification is between the zeros and the factors of Eq.~\eqref{eq:factorization} of the Letter, not an operator statement.

\section{Lattice numerics}\label{sec:S6}
The continuum moments of the Letter are those of the self-dual compact boson, which is the continuum limit of the spin-$\frac{1}{2}$ Heisenberg chain; Eq.~\eqref{eq:E} is the prediction for two blocks of that chain. The Heisenberg chain is interacting and carries marginal logarithmic corrections to scaling, so we test Eq.~\eqref{eq:E} in the half-filled tight-binding chain,
\begin{equation}
    H=-\sum_j(c_j^\dagger c_{j+1} + \text{h.c.})\,,
\end{equation}
whose normalized partial-transpose moments for two intervals coincide in the continuum with those of the self-dual boson \cite{Coser:2015eba}. The choice of subsystem matters here: in spin variables the two-block density matrix of the XX chain carries the Jordan--Wigner string through the gap, and its continuum limit is the compact boson at $\eta=2$ \cite{CKL1}.

For two blocks $A_1,A_2$ of $\ell$ sites separated by $d$ sites, $\rho_A$ is Gaussian and fixed by the two-point function
\begin{equation}
    C_{ij}=\langle c_i^\dagger c_j\rangle=\frac{\sin [\pi (i-j)/2]}{\pi (i-j)}\,,\qquad C_{ii}=\frac{1}{2}\,,
\end{equation}
restricted to $A$. Here $i,j$ are original lattice coordinates. We diagonalize $C_A=U\operatorname {diag}(\nu)U^\dagger$, write $\rho_A$ in the occupation basis of its eigenmodes, and rotate to the site basis by a sequence of nearest-neighbor Givens rotations, which act on occupation states without Jordan--Wigner strings.

In the site basis, ordered as $A_1$ followed by $A_2$, the transpose on $A_2$ exchanges the $A_2$ occupation labels of the bra and ket \cite{Eisler:2015tgq}. Because $\rho_A$ conserves $N_{A_1}+N_{A_2}$, the transpose conserves the imbalance $N_{A_1}-N_{A_2}$, and $\rho_A^{T_2}$ is block diagonal; we diagonalize each block exactly. For $\ell_1=\ell_2$, blocks of opposite imbalance have equal spectra by the reflection exchanging the two blocks. Every spectrum satisfies $\Tr\, \rho_A^{T_2}=1$ and $\Tr (\rho_A^{T_2})^2=\Tr\, \rho_A^2$ to $10^{-15}$. Each point is compared with the continuum at the lattice cross ratio $\X=\ell^2/(\ell+d)^2$. Figure~\ref{fig:E(X)} uses $\ell=4$--$7$ and $d\ge 2$. Fig.~\ref{fig:spectrum}(b) uses the full spectra for $\ell=5$--$7$ and $d=1$--$8$. Fig.~\ref{fig:shares} uses $\ell=7$ at three separations.

\begin{figure}[ht!]
    \centering
    \includegraphics[width=0.5\linewidth]{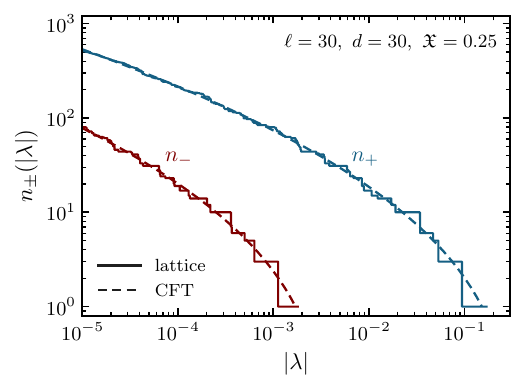}
    \caption{As in Fig.~\ref{fig:spectrum}(a), for two blocks of $\ell=30$ sites at separation $d=30$ ($\X=0.25$), with $R=128$.}
    \label{fig:spectrum2}
\end{figure}

Blocks of size $\ell=70$ and 30 sites, used in Fig.~\ref{fig:spectrum}(a) and Fig.~\ref{fig:spectrum2}, respectively, are beyond exact diagonalization. Before transposition, we retain the $R=128$ eigenstates with the largest eigenvalues of the reduced density matrix of each interval, reducing the total dimension of the product basis from $2^{2\ell}$ to $R^2$.
\end{document}